\documentclass[acmsmall,nonacm]{acmart}

\usepackage{tikz}
\usetikzlibrary{arrows.meta}

\setcopyright{none}
\newcommand{\Ot}{\widetilde O}
\newcommand{\inn}{N^-}
\newcommand{\indeg}{d^-}
\newcommand{\cert}{C}
\newcommand{\pending}{A}
\newcommand{\Lids}{L_N}
\newcommand{\Lup}{\widehat L_N}
\newcommand{\blen}{\mathcal B}
\newcommand{\reach}{\mathcal R(X)}

\begin{document}

\title{Arc-Sensitive Gossiping in Directed Radio Networks}
\author{Qin Xin}
\affiliation{%
  \department{Faculty of Science and Technology}
  \institution{University of the Faroe Islands}
  \city{T\'orshavn}
  \country{Faroe Islands}}
\email{qinx@setur.fo}

\begin{abstract}
We give a deterministic gossiping protocol for strongly connected
directed radio networks with $n$ stations and $m$ arcs. It takes
$\Ot(\min\{n^{4/3},n^{4/5}m^{2/5}\})$ rounds without knowing $m$.
Stations know $n$ and a polynomial identifier range. They have
unrestricted packets, no topology information, and no collision
detection. For $m=\Theta(n^\gamma)$, the bound improves the
previous upper-bound exponent throughout $1<\gamma<4/3$.

The protocol schedules transmissions between high-indegree stations
through paths of low-indegree relays. Even a network with linearly
many arcs can induce a complete graph of such connections. We bound
three costs along a path separately, accounting for competing senders,
contention at the last relay hop, and time spent traversing relays.
Each pass delivers the records needed to certify these bounds for
paths twice as long. Simultaneous broadcasts let a referee publish
records from any station that crosses a threshold. This also gives
$O(n^{4/3}(\log n)^{4/3}(\log\log n)^{2/3})$ rounds on arbitrary
networks in the model. A refinement gives $\Ot(n+(n(m-n))^{3/5})$
rounds, nearly linear when $m-n=O(n^{2/3})$.
\end{abstract}

\maketitle

\section{Introduction}

How much faster can stations exchange their records when few radio
links are present? In a directed network, even a linear number of arcs
allows one station to have every other station as an in-neighbor.
A packet can carry arbitrarily many records, but a listener receives
it only if exactly one in-neighbor transmits. On an unknown topology,
a protocol must arrange such transmissions in the order needed to
move records along paths.

In gossiping, each of $n$ stations must learn all $n$ original records.
Information travels at most one arc per round, so a directed cycle
requires at least $n-1$ rounds. The general upper bound of
G\k{a}sieniec, Radzik, and Xin~\cite{grx} is $\Ot(n^{4/3})$.
For networks with $m$ arcs, Wu and Chrobak~\cite{wc} give an
$\Ot((nm)^{3/5})$ bound for identifiers in a linear range. Receipt
replay~\cite{xin} extends it to polynomial ranges. We improve the
dependence on $m$ by separating the stations that determine the
order of propagation from the relays that implement each hop.
Throughout, write
$\ell=\lceil\log_2(2n)\rceil$ and
$\lambda_0=\lceil\log_2(2\ell)\rceil$.

\begin{theorem}[Arc-sensitive gossiping]\label{thm:arc}
In the model of Section~\ref{sec:model}, deterministic gossiping
without knowledge of $m$ takes
\[
  O\!\left(\min\!\left\{
    n^{4/3}\ell^{4/3}\lambda_0^{2/3},\
    n^{4/5}m^{2/5}\ell^{3/2}\lambda_0^{3/5}
  \right\}\right)
\]
rounds.
\end{theorem}

The new density term is $(n/m)^{1/5}$ times $(nm)^{3/5}$.
Since $m\ge n$, the bound matches or improves the earlier minimum
for every $m$, up to polylogarithmic factors (Table~\ref{tab:bounds}).
For $m=\Theta(n^\gamma)$, the density term reaches exponent $4/3$
at $\gamma=4/3$, compared with $11/9$ previously. At $\gamma=11/9$
the exponent falls from $4/3$ to $58/45$, the largest decrease.
Appendix~\ref{app:degree-profile} gives the full comparison.
Corollary~\ref{cor:surplus} gives $\Ot(n+(n\sigma)^{3/5})$ for
surplus $\sigma=m-n$, nearly linear for $\sigma=O(n^{2/3})$.

\begin{table}[t]
\caption{Round bounds for strongly connected directed
radio networks without topology knowledge. $N$ denotes the
identifier range and $\Ot$ suppresses polylogarithmic factors.}
\label{tab:bounds}
\centering
\begin{tabular}{@{}lll@{}}
\toprule
Work & Identifier range & Round bound \\
\midrule
G\k{a}sieniec, Radzik, Xin~\cite{grx} & polynomial & $\Ot(n^{4/3})$ \\
Wu, Chrobak~\cite{wc} & linear & $\Ot((nm)^{3/5})$ \\
Xin, amplified pruning~\cite{xinprune} & polynomial &
  $\Ot(\min\{n^{4/3},N+(nm)^{3/5}\})$ \\
Xin, sparse reporting~\cite{xin} & polynomial &
  $\Ot(\min\{n^{4/3},(nm)^{3/5}\})$ \\
Theorem~\ref{thm:arc} & polynomial &
  $\Ot(\min\{n^{4/3},n^{4/5}m^{2/5}\})$ \\
\bottomrule
\end{tabular}
\end{table}

\paragraph{Technical approach.}
Call high-indegree stations \emph{heads} and the others \emph{relays}.
A quotient arc joins two heads if a directed path between them has
only relays as internal vertices. Even a sparse network can have a
complete quotient. To avoid constructing it, each relay learns which
pending heads can reach it and a bound on their travel times.

A pass along a quotient path must isolate the sending heads in
order, allow time for relay travel, and isolate a last relay on
each indirect hop. We control these costs separately. When few relays
can complete a hop, we coordinate a head row and a relay row.
When many can, we exploit the freedom to hear any one of them.
On a simple path without forward shortcuts, different hops cannot
share a relay. This makes the sets of possible last relays disjoint
and lets us charge travel to distinct relay records.

The endpoint learns the records of competing heads and relays.
A station holding enough unpublished records can report them as
a witness~\cite{xin}. A referee needs only one such report, so all
qualifying stations can start together. Publication removes the
reported owners from subsequent tests. Once no witness remains,
each surviving path meets tighter bounds. Joining two such paths
doubles the length covered by the next pass.

Raising the degree threshold $K$ lowers the head count bound
and raises the relay travel bound. Section~\ref{sec:doubling} balances
$n(m/K)^{1/3}$ and $\sqrt{nKm}$ up to logarithmic factors, yielding
$n^{4/5}m^{2/5}$. We first prove the underlying argument on the
physical graph, where only one contention bound is needed.

\begin{theorem}[Threshold-witness gossiping]\label{thm:general}
There is a deterministic gossiping protocol that uses
\[
  O\bigl(n^{4/3}(\log(2n))^{4/3}(\log\log(4n))^{2/3}\bigr)
\]
rounds on every network in the model of Section~\ref{sec:model}.
\end{theorem}

Section~\ref{sec:model} develops the common primitives.
Section~\ref{sec:threshold} proves Theorem~\ref{thm:general}.
Section~\ref{sec:arc} extends the argument to the quotient, and
Section~\ref{sec:discussion} gives two consequences.

\section{Related work}\label{sec:related}

\paragraph{Broadcasting and topology knowledge.}
Broadcasting may require $\Omega(\log^2 n)$ rounds even at radius
two~\cite{ablp}. Selective families~\cite{cms} are central to
upper bounds on unknown topologies~\cite{cgr,cr,demarco}.
Czumaj and Davies~\cite{cd,cdsync} use activation-dependent schedules,
which we adapt to simultaneous broadcasts of distinct witnesses.
Work on known topologies, geometric networks, and labeling
schemes~\cite{gpxdc,cmx,mwxplanar,gpxknown,xmy,gjp} exploits structural
information. Our gathering tree is built from paths discovered through
successful receptions.

\paragraph{Gossiping.}
Early work treats linear identifiers~\cite{cgr}, adaptive
bounds~\cite{gl}, and large labels~\cite{gppr}.
G\k{a}sieniec, Radzik, and Xin~\cite{grx} combine ordered propagation
with publication to obtain the general $\Ot(n^{4/3})$ bound.
Kuschner et al.~\cite{ksyc} schedule $k$ contenders in any prescribed
order with $O(k^2\log N)$ rows. Section~3 of their preprint derives
$O(n^{4/3}(\log n)^2(\log\log n)^{2/3})$ rounds using binary search
for a qualifying station. Theorem~2 there displays a single power
of $\log n$. Our comparison concerns the derivation in Section~3.

Wu and Chrobak~\cite{wc} use degree classes and repeated copies to
obtain $\Ot((nm)^{3/5})$ for $N=O(n)$ and $\Ot(n\sqrt\Delta)$ for
directed $\Delta$-regular graphs. For regular graphs with polynomial
identifiers, Xin~\cite{xinprune} obtains
$\Ot(\min\{n\sqrt\Delta,n^2/\Delta\})$. Receipt replay~\cite{xin}
removes an additive identifier scan from the density bound.
We use the witness election, path certificates, and residual
completion argument of~\cite{xin}. The new step is to control
ordered head transmissions, relay exits, and travel simultaneously
on the quotient.

\paragraph{Designated-source communication.}
In designated-source dissemination, source information, labels,
and packet size affect the round bounds~\cite{kuschnerthesis,km,gh,mxunit}.
Many-to-many multicast in a known undirected network takes
$\Ot(d+k)$ rounds for $k$ participants at maximum pairwise distance
$d$~\cite{gkpx}.
Other results exploit participant information, aggregation, geometry,
or supplied coloring~\cite{ckr,xmzw,xinm2m}.
Corollary~\ref{cor:designated} combines sparse reporting~\cite{xin}
with the new gossiping bounds on unknown directed topologies.

\section{Model and primitives}\label{sec:model}

Let $G=(V,E)$ be a simple strongly connected digraph with
$n=|V|\ge 2$ and $m=|E|$. Station identifiers are distinct in
$[N]=\{1,\dots,N\}$, where $n\le N\le n^{C_0}$ for a fixed
constant $C_0$.
Initially each station knows $n$, $N$, and its own identifier. Neighbor
lists, topology, and arc count are unknown. In each synchronous round,
a station either transmits an unrestricted packet carrying its identifier
or listens. A listener receives a packet exactly when one in-neighbor
transmits. Silence and collision return the same null symbol.
We count radio rounds and allow unbounded local computation.
For each public schedule, stations enumerate finite tables in
lexicographic order and take the first passing the stated tests.
The probabilistic proofs guarantee termination. Break local ties
by identifier or lexicographic order.
Write $\inn(v)$ for the in-neighbors of $v$ and
$\inn[v]=\inn(v)\cup\{v\}$. The notation $\Ot$ suppresses factors
polylogarithmic in $n$. Logarithms are base two except for $\ln$.

\paragraph{Inventories and publication.}
Each station starts with its own record and the trivial path to itself.
On reception it merges records by owner identifier, retaining all
annotations and one directed path from each owner. It extends a
received path by the incoming arc and deletes cycles. A designated
referee $r$ \emph{publishes} a record by announcing it to all stations
and archiving its path to $r$. Only a completed announcement adds
the owner to the common ledger $\cert$. With $\pending=V\setminus\cert$,
each station can test its pending status and compute
$|\pending|=n-|\cert|$.

During a pass, senders forward their current inventories. During
\emph{cleanup}, stations repeatedly test a frozen snapshot against
the evolving ledger. A qualifying station supplies a \emph{witness}
containing selected records and their paths. Publication can remove
an owner from subsequent tests even if its record appears in many
snapshots. Only the forwarding state of a broadcast window resets.
Inventories, ledger entries, and archived paths persist within a trial.

\subsection{Selectors and probing}\label{sec:selectors}

In a row $F\subseteq[N]$, eligible stations in $F$ transmit and
all others listen. A row isolates $u$ in $U$ if $F\cap U=\{u\}$.
A partial selector with cap $K$ and $0\le e<K$ isolates all but at
most $e$ members of every $U$ of size at most $K$. For $e=0$ it is
a strong selector. We prove a version that can simultaneously isolate
a sender and one relay carrying its record. Write
$\Lids=\log(2N)$ and $\Lup=\lceil\Lids\rceil$.

\paragraph{Paired partial selectors.}
For integers $K,p\ge1$ and $0\le e<K$, there is a sequence of
$\lceil128K^2p\Lup/(e+1)\rceil$ pairs $(F,F')$ with the following
property. For $U\subseteq[N]$ of size at most $K$, give each $u\in U$ a nonempty
support $S_u\subseteq[N]$ of size at most $p$. For all but at most
$e$ members $u$, some pair satisfies
\[
        F\cap U=\{u\},\qquad |F'\cap S_u|=1 .
\]
The same sequence works for all assignments, including overlapping
supports. Taking $p=1$ and retaining the first rows gives ordinary
partial selectors.

To prove existence, choose every membership independently, with
probabilities $1/K$ in $F$ and $1/p$ in $F'$. Fix $U$ and $e+1$
specified members with supports of total size $w$. In one pair the
success events for distinct specified members are disjoint by the
first isolation. Each has probability at least $|S_u|/(16Kp)$,
since $(1-1/b)^{b-1}\ge1/4$ for $b\ge2$ and a cap of one gives
certain isolation. Summing over the specified members gives success
probability at least $w/(16Kp)$. Since $e+1\le\min\{K,w\}$, the
probability of missing them all throughout the sequence is at most
$\exp(-8Kw\Lup/(e+1))\le(2N)^{-8\max\{K,w\}}$.
For a given $w$, a padded list of $K$ labels marked by membership
in the specified subset, followed by the $w$ support labels with
end-of-list flags in increasing owner order, gives at most
$(2N+1)^K(2N)^w\le(2N)^{2K+w}$ choices. Summing over $w\ge1$
bounds the failure probability by $\sum_{w\ge1}(2N)^{-5w}<1$.
Testing the stated property on all finite assignments gives a
deterministic construction.

\paragraph{Half-probing.}
For a receiver $v$ and an eligibility set $Z$, the contender
set is $\inn[v]\cap Z$. Including $v$ when it is eligible
makes any row isolating an in-neighbor also ensure that $v$
listens. To \emph{half-probe} from at most $a$ eligible
stations, run partial selectors with dyadic caps up to the first
power of two at least $a$, allowing $\lfloor K/8\rfloor$
omissions at cap $K$. For $d\ge1$ eligible in-neighbors,
the first cap covering the closed set satisfies
$K\le2(d+1)$ and $\lfloor K/8\rfloor\le\lfloor d/2\rfloor$.
Thus in $O(a\Lids)$ rounds the receiver hears between
$\lceil d/2\rceil$ and $d$ distinct eligible in-neighbors. With
$d=0$ it hears none. We use a positive public cap in all cases.
Probing requires no prescribed order. To forward a record along a
path, successive senders must be isolated in order, possibly with
other schedules running between isolations.

\begin{lemma}[Ordered isolation with gaps]\label{lem:streams}
Fix a constant $a_*\ge1$ and a horizon $J$. For a contender set
$S\subseteq[N]$ and a sequence of nonempty demands $D_i\subseteq S$,
a scan inspects consecutive rows until a row isolates a member of
the current demand in $S$. After serving that demand, the scan may
skip rows. There exists a single $J$-row stream with the following
inspection budgets for every $S$ of size at most $k$, starting row,
and choice of gaps. A list of at most $a_*k$ singleton demands has
budget $O(k^2\log(2NJ))$. A list of pairwise disjoint demands of size
at least $s$ has budget $O((k^2/s)\log(2NJ))$. A scan that uses its
full budget within the horizon completes every demand. Skips consume
no inspections.
\end{lemma}

Appendix~\ref{app:ordered-schedules} gives the finite tests and
horizon choices. Starting at row one with no gaps gives the
$O(k^2\Lids)$ permutation-selector bound~\cite{ksyc} for the caps
used here. For disjoint demands and $s\le k/2$,
Appendix~\ref{app:selector-lower} proves a lower bound of
$\Omega(k^2/s)$ for a single fixed sequence of rows.

\subsection{Broadcasting and threshold reporting}\label{sec:witnesses}

Write $\blen(s)=s\Lids\lambda_0$ for $1\le s\le n$.
The age-dependent probabilities and load argument in
Lemma~\ref{lem:activation} follow Czumaj and Davies~\cite{cd}.
We specify a finite table for public $n,N$ and verify an explicit
deadline linear in the tested set size. The same table handles
distinct witnesses and partial dissemination~\cite{xin} in
Lemma~\ref{lem:witness}.

Let $L_0=\lfloor L_N\rfloor$ and $a=128$.
Put $\tau(s)=a^2sL_0$ for
$0\le s\le n$, and $d=1+\lambda_0$. The table has frames
$0\le j<\tau(n)$ and slots $0\le i<d$ in each frame.
Label $v$ is silent before its activation frame $\omega_v$,
then follows the entry $(v,\omega_v,j,i)$ in slot $i$ of
frame $j$.

\begin{lemma}[Finite activation schedule]\label{lem:activation}
There is a transmission table such that, for any set of
$1\le s\le n$ labels and any activation pattern with at least
one activation, a slot with exactly one transmitter occurs
within $\tau(s)$ frames beginning at the first activation,
whenever this interval fits in the table. Some labels may stay
inactive.
\end{lemma}

Appendix~\ref{app:activation} proves existence by analyzing minimum-size
failures and geometrically decreasing transmission probabilities.
With $a=128$, the total failure probability is at most
$(e^{618/65}-1)^{-1}<1$. The following lemma turns the local singleton
guarantee into a deadline for dissemination.

\begin{lemma}[Simultaneous witness broadcast]\label{lem:witness}
For any $1\le s\le n$, let a nonempty set of seeds start a
common window with possibly different witness packets. Within
$d\tau(s)=O(\blen(s))$ rounds, at least $s$ stations each hold
a witness and a directed path from its seed.
\end{lemma}

\begin{proof}
Seeds are active in frame zero. An inactive station listens for
the entire frame, saves its first witness, and activates at the
next boundary. Active stations remain active and send the saved
witness with its path in the slots prescribed by the table.
Take a simple path $p_0,\ldots,p_\nu$ from a seed to
an unseeded target. Assign each station to part $i$ if $p_i$
is the last positive-index path vertex to which it has an arc.
Stations with no such arc cannot interfere at these vertices.
The \emph{leading part} is the highest-index part containing an
active station. It exists because $p_0$ is active and has an arc
to $p_1$. Its index never decreases. While part
$i$ leads and the target is uninformed, $p_i$ listens. For $i<\nu$,
the arc $p_i\to p_{i+1}$ places $p_i$ in a higher part, so its
activation would contradict the maximality of $i$. For $i=\nu$,
the target is still inactive.
Every active in-neighbor of $p_i$ belongs to part $i$, since the
arc into $p_i$ places it in a part of index at least $i$.

On any $g$-vertex graph containing this path, a leading part with
$q$ labels leads for at most $\tau(q)$ frames. Indeed, its lead
starts at its first activation, since a higher active part would
preclude it from ever leading. Inductively, earlier leading parts
have used at most $\tau(g-q)$ frames by disjointness and linearity.
The next $\tau(q)$ frames fit within $\tau(g)\le\tau(n)$.
If part $i$ leads throughout them, Lemma~\ref{lem:activation} gives
a singleton transmission to $p_i$. This informs the target or
activates a higher part by the next frame boundary. Summation over
leading parts gives the deadline $\tau(g)$, including activation delays.

If fewer than $s$ stations hold witnesses after $\tau(s)$
frames in $G$, keep just these holders and one of their
out-neighbors outside the holder set. This neighbor exists
by strong connectivity and is reachable via a holder's reception
path followed by one arc. Run the same table with the original
$n,N$ on the retained graph. The deleted stations sent nothing,
so the retained histories coincide through the deadline. Yet this
graph has at most $s$ vertices, and the path argument guarantees
reception at the extra vertex by $\tau(s)$, a contradiction.
\end{proof}

In a full $O(\blen(n))$-round window, every station learns whether any
seed exists. With a local flag enabling each seed, the window thus
implements a common OR. Binary search with flags for identifiers at
most the query value elects the minimum identifier as referee $r$.
The referee broadcasts its original and initializes the ledger with
the trivial certificate.

Election requires a specific identifier. Cleanup can use the inventory
of any qualifying station. When all qualifying stations seed the same
window, the referee obtains a witness carrying both the records and
their certificates. This replaces a binary search over identifiers
using $O(\log N)$ common OR windows~\cite{ksyc} with one reporting
window. A second window announces the certified records.

\begin{lemma}[Threshold cleanup]\label{lem:cleanup}
A test selects pending records in a frozen inventory using a fixed
annotation predicate and compares their total weight with a positive
threshold. Each test fixes a nonnegative weight per owner.
Unit weights give counts. A cleanup for a public list of tests takes
$O(\blen(n))$ rounds per iteration.
A successful iteration publishes a nonempty set meeting one
threshold, counting each owner once. On failure, all stations
learn that no frozen inventory qualifies.
\end{lemma}

\begin{proof}
Each station tests its snapshot against the current ledger.
Each qualifying station seeds a witness listing its satisfied tests,
their records, and the stored paths.
Lemma~\ref{lem:witness} delivers a witness to $r$ whenever a seed
exists. The referee uses its own witness if it qualifies, and
otherwise uses the first one received. In a fresh single-seed window,
it publishes the records for the first satisfied test in the public
order. For each original, it concatenates the owner-to-seed and
seed-to-referee paths and deletes cycles. Each test counts an owner once.
If no station qualifies, $r$ receives no witness and the
same announcement window carries a stop flag. All stations
process the announcement at its end and thus agree on the
ledger and on whether to continue.
\end{proof}

Charge each successful iteration to the test whose records it
publishes. With threshold $g$ and total possible owner weight $W'$,
at most $W'/g$ iterations can be charged to that test over the trial.
Each owner contributes only at its first publication. A negative
announcement certifies exhaustion. An uncapped cleanup terminates
within $n+1$ iterations, and a public cap can end it earlier.

\subsection{Pruning and frontier collection}\label{sec:frontier}

Repeated probing reduces contention where a pass will run. At the
end of the protocol, the same probes collect the remaining records at
the boundary of the published set.

\begin{lemma}[Probing and pruning]\label{lem:pruning}
Let $h\ge1$ be an integer and let $\ell=\lceil\log_2(2n)\rceil$.
Suppose each probe supplies every designated receiver with the originals
of at least half of its eligible pending owners, and each subsequent
cleanup leaves fewer than $h$ of those probed originals pending at
every surviving receiver. If the receiver sets and their eligible pending
owner sets only shrink, then after $\ell$ probe--cleanup repetitions
each surviving receiver has at most $3h$ eligible pending owners.
\end{lemma}

\begin{proof}
Fix a receiver that survives all repetitions. If its old count is $d$,
at most $d/2$ originals were missed and at most $h-1$ of the probed
originals remain pending. Monotonicity gives a new count at most
$d/2+h-1$, even if further owners are removed. Iteration bounds the
count after $j$ repetitions by $n/2^j+2(h-1)$.
Since $2^\ell\ge2n$, the bound at $j=\ell$ is at most $3h$.
The same argument permits the receiver's own original and tagged records.
\end{proof}

\begin{lemma}[Exact frontier collection]\label{lem:frontier}
Fix sets $S_f\subseteq\cert$ of designated receivers and $Z$ of
eligible senders, with membership locally testable throughout the
collection. In $O(\blen(n)\log(2n))$ rounds the
referee can gather the inventories of the published stations
and of every $z\in Z$ with an arc into $S_f$. It can then
publish a chosen subset of the collected records.
\end{lemma}

\begin{proof}
Every vertex in the union of archived paths reaches $r$. Choose
parents of strictly smaller hop distance to $r$ in this union to
obtain a directed in-tree containing all published stations. The
referee broadcasts a postorder schedule in which each nonroot vertex
has a dedicated slot to send its accumulated report while all others
listen. A scheduled vertex participates regardless of its pending status.
Pad the postorder schedule to $n-1$ slots, including idle slots.
The referee gathers the designated reports in $O(\blen(n))$ rounds,
including the schedule broadcast.

Freeze inventories at entry. Use the tree to gather the published
stations' snapshots, including the referee's own. Maintain a list of
collected sender labels, initially empty.
Half-probe from the senders in $Z$ absent from that list. Each receiver in
$S_f$ reports the packets it heard via the tree, using separate
report buffers so that the frozen packets remain unchanged. The referee
broadcasts the reported sender labels to extend the list.
One report per sender suffices because packets are frozen.
The list only grows. At most half of each receiver's uncollected
eligible in-neighbors remain per iteration, and after $\ell$ iterations
there are none. Each iteration costs $O(n\Lids)$ for probing and
tree gathering and $O(\blen(n))$ for the list broadcast.
For each collected record, concatenate its stored path, the frontier
arc (if probed), and the reporting station's tree route to $r$.
The referee deletes cycles and broadcasts the chosen records.
\end{proof}

We call a pending station with an arc into $\cert$ a \emph{frontier
sender}. Taking $S_f=\cert$ and $Z=\pending$ collects precisely this
boundary in addition to the published stations.

\section{Gossiping with threshold witnesses}\label{sec:threshold}

On the physical graph, a single contender set serves two purposes.
The union of closed pending in-neighborhoods gives a cap for isolating
transmissions along a path. The endpoint then holds the originals of
those contenders, so cleanup can reduce the same union.

\begin{proof}[Proof of Theorem~\ref{thm:general}]
Elect $r$ and publish its original. Fix a threshold
$1\le h\le n$. Each cleanup tests for
$h$ pending originals. By Lemma~\ref{lem:cleanup} and
the publication accounting, there are at most
$\lfloor n/h\rfloor$ successful iterations in total.

\emph{Initialization.}
Half-probe from the pending stations and clean up at threshold
$h$. Each pending receiver includes its own original. By
Lemma~\ref{lem:pruning}, $\lceil\log(2n)\rceil$ repetitions
leave at most $3h$ pending stations in each surviving
receiver's closed in-neighborhood.

\emph{Doubling the path length.}
For a simple path $P$ in $G[\pending]$, put
$U(P)=\bigcup_{v\in P}(\inn[v]\cap\pending)$.
Maintain $|U(P)|\le 4h$ for paths of at most $j$ vertices,
starting with $j=1$. To route a record from $U(P)$ to the
endpoint, follow a suffix of $P$, preceded for an off-path
owner by one hop onto $P$.
The senders along either route are distinct members of $U(P)$, and
each receiving vertex has closed contention contained in $U(P)$.
A row isolating the required sender therefore makes the receiver
listen and delivers the packet. With only pending stations eligible,
a cap-$4h$ permutation selector
supplies the required rows in order. Transmitting live inventories
lets the same pass serve all routes.

Freeze the inventories and clean up to exhaustion. For any surviving
path on at most $j$ vertices, the endpoint snapshot contains all
originals from the old union. Fewer than $h$ remain pending.
Partition a surviving path on at most $2j$ vertices into at most two
consecutive subpaths on at most $j$ vertices. Their new unions cover
its union, which thus has size less than $2h$.
Use the public scales
$j=1,2,4,\ldots,2^{\lceil\log h\rceil}$. After cleanup
at the last scale, a pending path on $h$ vertices would
contribute $h$ of its own labels to a surviving union
of size less than $h$. Consequently all remaining simple pending paths have fewer than $h$
vertices, and the final cap applies to every such path.

\emph{Completion and cost.}
Run one last pass at the final cap. For each pending owner, take a
simple route to $r$ and stop at the first published station. The final
pass moves the original along the pending prefix to a frontier sender.
Apply Lemma~\ref{lem:frontier} with
$S_f=\cert$ and $Z=\pending$ to collect and publish the
remaining originals. Setup, probes, negative cleanup answers,
and frontier collection take $O(\blen(n)\ell)$ rounds.
There are $O(\ell)$ passes of length $O(h^2\Lids)$ and at most
$n/h$ successful iterations of cost $O(\blen(n))$. Summing gives
\[
 O\left(\blen(n)\ell+\Lids\left(h^2\ell+\frac{n^2\lambda_0}{h}\right)\right).
\]
The pass and publication terms balance at
$h^3=n^2\lambda_0/\ell$. Round up to
$h_{\mathrm{gen}}=\lceil(n^2\lambda_0/\ell)^{1/3}\rceil$.
This lies in $[1,n]$ since $\lambda_0\le\ell\le n$.
Substitution, using $\Lids=O(\ell)$, gives the general branch cost
\begin{equation}\label{eq:general-cost}
 O(G(n)),\qquad G(n)=n^{4/3}\ell^{4/3}\lambda_0^{2/3}.
\end{equation}
The setup cost is $O(n\ell^2\lambda_0)$, since $\Lids=O(\ell)$, and
$n\ell^2\lambda_0/G(n)=(\ell^2\lambda_0/n)^{1/3}=O(1)$.
A binary search per publication would increase
the publication term by a factor of $\Lids$ and the
balanced round bound by a factor of $\Lids^{2/3}$.
\end{proof}

\section{Arc-sensitive gossiping}\label{sec:arc}

On the physical graph, one contender union governs both propagation
and cleanup. An indirect quotient hop also incurs relay travel time
and contention at the receiving head among its relay in-neighbors. We address
these costs in a trial with public parameters $(K,B,D,h,t,c,R)$.
Here $K$ splits stations into heads and relays, and $B,D$ cap the
head and tag-owner populations. The thresholds $h,t,R$ govern
publication, with $R$ also bounding relay travel. The support threshold
$c$ selects the exit schedule. We prove progress under valid caps
and show that an underestimate cannot produce false completion.

Elect $r$ and publish its original, leaving a pending set $A_0$. For an integer $K\ge1$, half-probe from $A_0$.
Let $H$ consist of the pending receivers that hear more than
$K$ distinct senders. Set $L=A_0\setminus H$ and $b=|H|$.
Call $H$ the set of \emph{heads} and $L$ the set of \emph{relays}.
Membership is locally known and fixed throughout the trial.
Write $\sigma=m-n$. Every head accounts for at least $K$ units of
this surplus because it has more than $K$ incoming arcs from $A_0$.
A relay's indegree from $A_0$ is at most twice the count it heard.
Thus
\begin{equation}\label{eq:class}
 bK\le \sigma,\qquad \indeg_{G[L]}(v)\le 2K\quad (v\in L).
\end{equation}
Let $L_{\rm tag}=\bigcup_{v\in H}(\inn(v)\cap L)$ be the fixed
population of potential tagged relay owners. Since $|L|=n-1-b$ and
$\sum_{v\in H}\indeg(v)\le b+\sigma$, we have
\begin{equation}\label{eq:tag-cap}
 |L_{\rm tag}|\le\min\{n-1-b,b+\sigma\}
 \le\min\{n,(1+1/K)\sigma\}.
\end{equation}
Choose public caps satisfying $1\le B\le D\le n$. A trial has valid
population caps when $b\le B$ and $|L_{\rm tag}|\le D$.
Section~\ref{sec:doubling} chooses these caps from the arc estimates.

\subsection{Weighted relay sweeps and the pending-route invariant}\label{sec:relays}

The relay schedule budgets time by receiver indegree. Each relay $v$
uses an $L$-only half-probe to obtain a dyadic cap $k(v)$ on its
closed relay in-neighborhood. If $v$ hears
$q_v$ distinct senders, then
$1+\indeg_{G[L]}(v)\le 2q_v+1\le 1+2\indeg_{G[L]}(v)$.
Rounding $2q_v+1$ up to a power of two gives
$k(v)=\Theta(1+\indeg_{G[L]}(v))$. Let $\kappa$ be the
first power of two at least $4K+1$. Every $k(v)$ is at most
$\kappa$ by~\eqref{eq:class}. To account for transfer time, put
$w(v)=\kappa k(v)$, $W=\sum_{v\in L}w(v)$, and
$w_{\max}=\max_{v\in L}w(v)$. Since $\kappa=O(K)$
and $m\ge n$,
\begin{equation}\label{eq:relayweight}
 w_{\max}=O(K^2),\qquad
 W=O\!\left(K\sum_{v\in L}(1+\indeg_{G[L]}(v))\right)
   =O(K(n+m)).
\end{equation}
In particular, $W=O(KM)$ when $M\ge m$. Only the analysis uses $W$.
Take $w_{\max}=0$ if $L$ is empty. Each owner now annotates
its original with its class and, for relays, its weight. Copies sent
by the owner carry these annotations. A test counts a record only
if it bears the required annotations. Merging copies preserves them.

\paragraph{Periodic relay transfers.}
On relay slots $j=1,2,\ldots$, repeat the strong selector
for each dyadic $k\le\kappa$ at $j\equiv\kappa/k\pmod{2\kappa/k}$.
The slot sets have distinct two-adic valuations, so at most one
selector advances in each slot. All relays, including published ones,
follow its current row. Unassigned slots are idle. A cap-$k$ selector has $128k^2\Lup$
rows and advances every $2\kappa/k$ slots, so any $256\kappa k\Lup$
consecutive slots contain a full period. For an arc $y\to v$ in
$L$, the selector for $k(v)$ isolates $y$ in the closed relay
in-neighborhood of $v$. Thus $y$'s inventory at any starting time
reaches $v$ within $256w(v)\Lup$ relay slots.

A path's \emph{receiver weight} sums $w(v)$ over the vertices after
its start. A \emph{sweep} of budget $S$ runs for $512S\Lup$ relay
slots. Applying the arc guarantee successively carries inventories
along every relay path of receiver weight at most $S$. The factor
two allows the interleaving in Corollary~\ref{cor:surplus}. Both
schedules work from any starting slot, independently of the ledger.

Use a public $R$ that satisfies $R\ge w_{\max}$, as
specified in Section~\ref{sec:doubling}. Sweep for paths of weight
at most $2R$ and clean up at threshold $R$ on the
weight of pending relay originals in a frozen inventory.
After cleanup every simple all-pending relay path has total vertex
weight less than $R$. Indeed, a counterexample has a first prefix of
weight at least $R$ and at most $2R$, since each vertex weighs at most
$R$. This prefix was pending before the sweep. Its originals all reach
its endpoint (the receiver-weight length is no larger than its total
vertex weight), so the frozen inventory would still qualify after
cleanup, a contradiction. The bound persists under further publication
and limits travel along simple pending relay paths.

\paragraph{Seeding and gathering from published relays.}
Write $X=H\setminus\cert$, and fix public thresholds
$1\le h\le t$. Half-probe into $L$ from $X$, with
public sender bound $B$, and clean up at threshold $h$ on
pending head originals.
After $\ell$ repetitions, Lemma~\ref{lem:pruning} bounds the pending
head in-neighbors of each relay by $3h$. Since relays listen throughout,
a cap-$3h$ strong selector delivers every pending head's inventory
to its relay out-neighbors in $O(h^2\Lids)$ rounds. We call this
\emph{exact seeding}. The cap persists as $X$ shrinks.

An \emph{absorption} gathers published relay inventories along the
certified tree of Lemma~\ref{lem:frontier} and publishes the pending
head records it finds. Before the first absorption, run exact seeding
and a sweep of weight $2R$. On any simple route from a pending head
through relays to the first published relay, the pending relay prefix
has weight less than $R$ and the published relay adds at most $R$.
The sweep therefore supplies that head's original to a published relay.
Absorption publishes head records only. It establishes the
\emph{pending-route invariant}, under which every relay reachable from
a pending head through relays alone is pending. Consequently the bound
on pending relay paths applies to every simple relay route from a surviving head.

\paragraph{Distances and eligibility.}
To compute the relay distances $\delta(u,x)$ for $u\in X$ and
$x\in L$, use exact seeding and a sweep of relay weight $R$ after
the first absorption. The distance is the minimum sum of relay weights
on a route from $u$ to $x$ whose vertices after $u$ lie in $L$,
and $+\infty$ when no route exists. Start with empty distance tables.
An exact seeding reception
from $u$ at $x$ initializes $w(x)$. Relays send their tables
with their live inventories. A receiving relay adds its own
weight to the received values and keeps the minimum for each
head. Every finite entry is the weight of a genuine directed walk, hence
cannot underestimate the shortest distance. Moreover, a relay with a
finite entry for $u$ holds $u$'s original, since seeding initializes
both and each relaxation transmits both. Conversely, a minimum-weight
route is simple by positivity and uses only pending relays by absorption.
Its weight is less than $R$. After seeding its first relay, the sweep
propagates entries no larger than the corresponding prefix weights
within the receiver-weight travel budget. Every reachable relay thus
obtains the exact distance and retains the head's record.

Reachable relays retain the head originals even after publication.
Later absorptions therefore use only tree gathering and a publication
window. In $O(\blen(n))$ rounds, they publish every pending head that
can reach a published relay, restoring the pending-route invariant.

Freeze the tables. Write $\reach$ for the relays with a finite
entry for some $u\in X$. Each relay tests this locally. The set
shrinks with $X$, and $\reach\subseteq L\setminus\cert$ after each
absorption. A cleanup can temporarily violate this inclusion.
We finish the cleanup and absorb once before using it again.
For a row $F$ and finite radius $\rho$, define
\[
 L_\rho(F)=\{x\in L:\delta(u,x)\le\rho
                   \text{ for some }u\in F\cap X\}.
\]
A relay tests this radius condition from its table, the row, and
the ledger. A head determines its membership in $X$ from its
class and the ledger.

\subsection{Physical and quotient contention caps}\label{sec:caps}

The distance tables specify which relays can contend at a head.
Bounding the number of these physical contenders gives a way to
probe the potentially larger set of quotient predecessors.

\paragraph{Physical incoming cap.}
Half-probe from $\reach$ into the heads, with each eligible relay
sending its own original. A head receiving such an original tags
it with the actual owner-to-head arc. Tags are created only by
these direct receptions, including in the preparatory probe of
Lemma~\ref{lem:quotientpass}, and persist when forwarded. Every
tagged owner therefore belongs to $L_{\rm tag}$.
Clean up at threshold $t$ on distinct pending tagged relay originals
and absorb. Since $\reach$ shrinks, $\ell$ repetitions and
Lemma~\ref{lem:pruning} leave at most $3t$ eligible physical
relay in-neighbors at each pending head.

\paragraph{Quotient incoming cap.}
Define $Q$ on $H$ with arc $u\to v$ when distinct
heads are joined by a physical path from $u$ to $v$
with internal vertices in $L$. Use $\inn_Q[v]$ for the
closed in-neighborhood in $Q$. Even $\Theta(n)$ physical arcs can make $Q$ complete
(Appendix~\ref{app:degree-profile}). A separate relay selector per
head row would cost a second logarithmic factor. We instead choose
the two rows jointly.

Fix $c_0=\lceil t/\sqrt B\rceil$. Use the dyadic caps $k$ of a
half-probe up to the first power of two at least $B$. At each cap,
run the paired selector of Section~\ref{sec:selectors} with parameters
$(k,p,e)=(k,c_0,\lfloor k/8\rfloor)$. A pair takes two slots.
First the heads in $F\cap X$ send. Then the relays in $F'$ reachable
from some head in $F\cap X$ send. Every sender transmits its inventory.
After all pairs, run a single partial selector on $\reach$ with cap
$3t$ and $c_0-1$ omissions, valid since $1\le c_0\le t$.
The ledger stays fixed during the probe.

Fix a pending head $v$ and put $U=\inn_Q[v]\cap X$. For each
$u\in U\setminus\{v\}$ without a physical arc into $v$, let $S_u$
be the relay in-neighbors of $v$ reachable from $u$ through relays.
They all hold $u$'s original. Assign $S_u$ to $u$ if $|S_u|\le c_0$
and arbitrary singleton supports to all remaining members of $U$.
Only the analysis uses these assignments.

When $F$ isolates a physical predecessor in $U$, the first slot
delivers its record because $U$ contains $v$ and all its pending
head in-neighbors. If the pair serves an indirect predecessor $u$
with $|S_u|\le c_0$, the eligible relay in-neighbors before filtering
by $F'$ are exactly $S_u$. Indeed, any selected head reaching one
belongs to $U$, so it must be $u$. The second slot delivers the
record via the unique member of $F'\cap S_u$. If $|S_u|>c_0$,
$v$ hears a member in the final selector, which misses at most
$c_0-1$ members of $\inn(v)\cap\reach$. This one selector suffices
for all large supports, even when they overlap.

The paired selectors use $O(kc_0\Lids)$ rounds per cap. Summing
the dyadic costs and including the last probe gives
\[
 O\bigl(\Lids[Bc_0+t^2/c_0]\bigr)
   =O\bigl(\Lids(B+t\sqrt B)\bigr).
\]
At the first cap covering $U$, at most $\lfloor k/8\rfloor\le
\lfloor |U|/2\rfloor$ members are missed, and $v$ holds its own
original. Thus $\ell$ repetitions with threshold-$h$ head cleanup
give the closed cap $3h$ by Lemma~\ref{lem:pruning}. Publishing
only heads preserves the pending-route invariant.

\subsection{An ordered pass through the quotient}\label{sec:ordered}

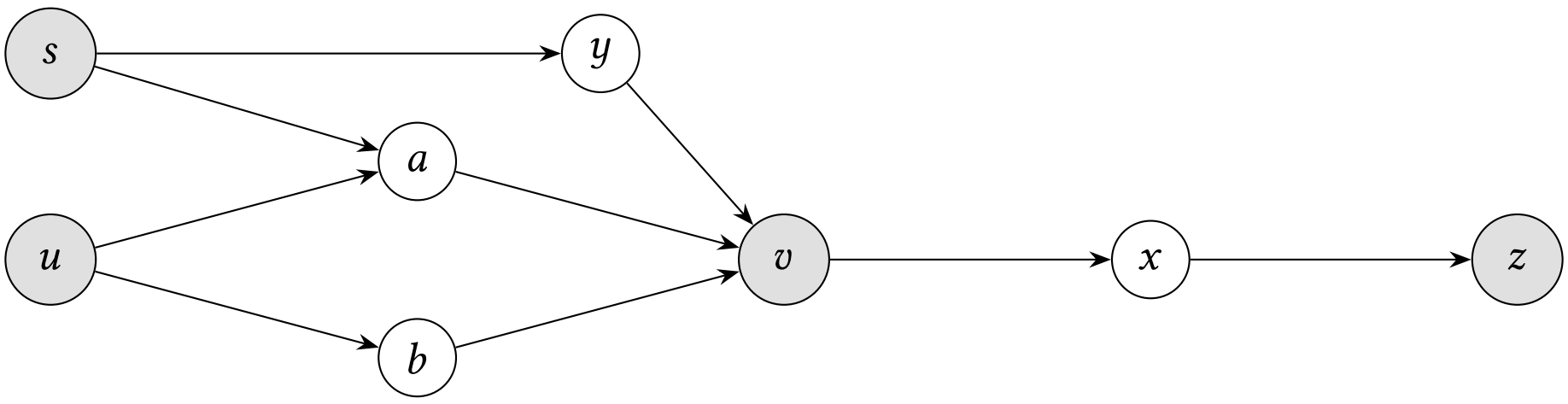
\begin{figure}[t]
\centering
\begin{tikzpicture}[
  x=1.42cm,y=0.76cm,>=Stealth,
  head/.style={draw,circle,fill=black!12,minimum size=7mm,inner sep=0pt},
  relay/.style={draw,circle,minimum size=6mm,inner sep=0pt}
]
  \node[head] (u) at (0,0) {$u$};
  \node[head] (v) at (4,0) {$v$};
  \node[head] (z) at (8,0) {$z$};
  \node[head] (s) at (0,2.1) {$s$};
  \node[relay] (a) at (2,1) {$a$};
  \node[relay] (b) at (2,-1) {$b$};
  \node[relay] (x) at (6,0) {$x$};
  \node[relay] (y) at (3,2.1) {$y$};
  \draw[->] (u) -- (a);
  \draw[->] (u) -- (b);
  \draw[->] (a) -- (v);
  \draw[->] (b) -- (v);
  \draw[->] (v) -- (x);
  \draw[->] (x) -- (z);
  \draw[->] (s) -- (a);
  \draw[->] (s) -- (y);
  \draw[->] (y) -- (v);
\end{tikzpicture}
\caption{A physical realization of the quotient path $(u,v,z)$.
Shading identifies heads, all of which are pending. With equal relay
weights and $c=2$, the hop $u\to v$ is heavy with support $\{a,b\}$,
and $v\to z$ is light with support $\{x\}$. Head $s$ can interfere
when $u$ seeds $a$. The physical exit row must isolate $a$ or $b$
among the contenders $\{a,b,y\}$.}
\label{fig:exits}
\Description{Directed graph with four distinguished stations u, v, z,
and s and four relays a, b, x, and y. From u, two relay paths
through a and b lead to v. From v, a relay path through x leads
to z. From s, arcs to a and y allow it to interfere at the
entry to a and at the exit to v.}
\end{figure}

The incoming caps govern single hops. To schedule a path, we need to
isolate its head transmissions and relay exits in order and allow
time for each relay transfer. A threshold $c\ge1$ lets light exits
use joint head--relay isolation while heavy exits share a physical
selector.
For a quotient arc $u\to v$ between pending heads, set
$\delta_{uv}=0$ if there is a physical arc $u\to v$.
Otherwise let $\delta_{uv}$ be the smallest $\delta(u,x)$
for relay in-neighbors $x$ of $v$, and let $\rho$ be
the smallest power of two at least $\delta_{uv}$.
The \emph{support} of this indirect hop consists of the
relay in-neighbors $x$ of $v$ with $\delta(u,x)\le\rho$.
Call the hop \emph{heavy} if its support has at least
$c$ members and \emph{light} otherwise (Figure~\ref{fig:exits}).
Hop costs and supports are determined by the fixed relay graph and
distances. Stations implement these hops using local distance-table
masks and public rows.

A quotient path is \emph{forward-shortcut-free} if it is
simple and there is no quotient arc from a vertex to a
later vertex beyond its successor. For a path $P$ in
$Q[X]$, define
\[
 U(P)=\bigcup_{v\in P}(\inn_Q[v]\cap X),\qquad
 Y(P)=\bigcup_{uv\text{ heavy on }P}(\inn(v)\cap\reach).
\]
The set $U(P)$ includes the path heads, and
$Y(P)\subseteq L_{\rm tag}\cap\reach$ includes every eligible
physical contender at a heavy exit. The pass will use the following
budgets, maintained by the induction in Section~\ref{sec:doubling}.
\begin{equation}\label{eq:pathcaps}
 |U(P)|\le8h,\qquad |Y(P)|\le4t,\qquad
 \sum_{uv\in P}\delta_{uv}\le2R.
\end{equation}
The first two budgets bound ordered searches, and the third bounds
relay waits. For every choice of realizations of a
forward-shortcut-free path, distinct hops have vertex-disjoint relay
portions. Indeed, for hops
$u_i\to u_{i+1}$ and $u_j\to u_{j+1}$ with $i<j$, a shared relay would
join the earlier prefix to the later suffix. Deleting cycles gives a
relay-internal path from $u_i$ to $u_{j+1}$, hence a forbidden forward
shortcut. In particular, heavy supports are pairwise disjoint. For
the number $q_H(P)$ of heavy hops, their supports have size at least
$c$ and lie in $Y(P)$. Hence $cq_H(P)\le |Y(P)|\le\min\{4t,D\}$
by~\eqref{eq:tag-cap} and~\eqref{eq:pathcaps}.

\begin{lemma}[Ordered head and relay frames]\label{lem:joint}
Fix a set of $1\le d\le J$ radii, integer caps $k,c\ge1$, and a
constant $a_*\ge1$. There is a public table of $J$ frames
$(F,\rho,F')$ with two label sets and one radius. Fix any
head contender set $U\subseteq[N]$ of size at most $k$.
A frame serves a head demand $u\in U$ when $F\cap U=\{u\}$.
It serves an exit demand $(u,\rho_*,S)$ when the same head isolation
holds, $\rho=\rho_*$, and $|F'\cap S|=1$. Here $u\in U$,
$\rho_*$ is a prescribed radius, and $S\subseteq[N]$ satisfies
$1\le |S|<c$. A scan of at most $a_*k$ such demands, in the sense of
Lemma~\ref{lem:streams}, has budget $O(k^2cd\log(2NJ))$.
This holds for any starting frame and for arbitrary gaps
between served demands, whenever the inspections fit.
\end{lemma}

Appendix~\ref{app:ordered-schedules} groups exit demands by dyadic
support size. Larger supports take more labels to describe but are easier to
isolate. Inspections for other classes count as gaps.

\begin{lemma}[Ordered quotient pass]\label{lem:quotientpass}
Assume valid population caps, the preceding distance tables, incoming
caps and relay transfer guarantee, and $\delta_{uv}<R$ on every
pending quotient arc. Take integers $1\le h\le t\le n$, $1\le c\le t$,
and $\max\{1,w_{\max}\}\le R\le n^{O(1)}$ with a fixed polynomial bound.
Set $J_H=h^2$ for $c=1$ and $J_H=ch^2\ell$ for $c>1$.
After a probe of length $O(t(1+h)\Lids)$, one public pass of length
\begin{equation}\label{eq:pass}
 O\bigl((R+J_H+t^2/c)\Lids\bigr)
\end{equation}
gives the following guarantees for every forward-shortcut-free
path $P$ satisfying~\eqref{eq:pathcaps}. The endpoint holds
the originals of all heads in $U(P)$ and tagged originals of
all but at most $t/4$ relays in $Y(P)$. It also holds the
originals of the distinct relay owners on one realization per
hop, with total weight at least $\sum_{uv\in P}\delta_{uv}$.
\end{lemma}

\begin{proof}
A preparatory probe on $\reach$ stores tags for the exit-contention
test. Use cap $3t$ and
$\lfloor t/(32(h+1))\rfloor$ omissions per head.
Since $1+\lfloor t/(32(h+1))\rfloor>t/(32(h+1))$, the partial
selector costs $O(t(1+h)\Lids)$ rounds. Each head tags the relay
originals it hears. A
four-slot cycle of the pass consists of one periodic relay slot, two
slots for a frame $(F,\rho,F')$, and one physical selector slot, in
that order. The frame slots use senders $F\cap X$ and
$F'\cap L_\rho(F)$, with head cap $8h$ and dyadic radii up to $2R$.
When $c=1$, every indirect hop is heavy, so the first frame slot
uses a head-only stream and the second is idle. The physical stream
uses $\reach$ and cap $7t$ to allow an entrance hop. Each stream
advances in every cycle. Senders forward live inventories, all other
stations listen, and the ledger and tables stay fixed.

\emph{Seeding.}
Fix a path and consider a hop $u\to v$ once the inventory being
followed reaches $u$. A row isolating $u$ in $U(P)$ immediately
delivers the inventory for a direct hop. For an indirect hop, choose
for each support member a minimum-weight route to it from $u$
followed by its arc into $v$. Any other head transmitting into a
first relay of one of these routes could follow the relay suffix to
$v$. It would belong to $\inn_Q[v]\cap X$, contradicting isolation
in $U(P)$. The first relays all listen in the head slot and receive
the inventory. The periodic relay stream then advances that inventory along each route.
The receiver-weight sum is at most $\rho\le2\delta_{uv}$. By the
per-arc guarantee, within $O(\delta_{uv}\Lids)$ relay slots every support
member holds the starting inventory together with all relay originals
on its chosen route. Each relay retains its own annotated original, so
induction on the receptions establishes the latter inclusion.

\emph{Reception at the next head.}
After the wait, a light hop uses a new frame serving its exit demand. Every
selected head that reaches a relay in-neighbor of $v$ belongs to
$\inn_Q[v]\cap X\subseteq U(P)$. The head isolation therefore
restricts such a head to $u$. Before filtering by $F'$, the eligible relay in-neighbors
of $v$ within radius $\rho$ are exactly the support. The row $F'$ isolates a support member while $v$ listens.
For a heavy hop, use a row of the physical stream isolating any
support member in the entire heavy-exit union. All eligible relay
in-neighbors of $v$ lie in that union, and heads listen in this slot.
The singleton therefore delivers the inventory and the originals on
its realizing route.

\emph{Routes to the endpoint.}
A head on $P$ follows its suffix. For a head in $U(P)$ outside $P$,
enter at its last quotient out-neighbor on $P$ and follow that suffix.
The entrance creates no forward shortcut by the choice of this
neighbor. All route heads lie in $U(P)$, and each receiving head lies
on $P$, so $U(P)$ still covers all closed head neighborhoods needed
for reception. The entrance adds less than $R$ to the cost. If heavy,
it adds at most $3t$ physical contenders and its support is disjoint
from the later supports. Thus each route separately has at most $8h$
heads, at most $7t$ heavy-exit contenders, and cost at most $3R$.
These bounds need hold only for one entrance at a time.

\emph{Pass length.}
Follow a copy along one such route, beginning each search at a fresh
cycle. Search first for head isolation. A direct hop finishes in that
cycle. For an indirect hop, allow $512\rho\Lup$ full cycles after
seeding, then search for its exit. Total waiting is at most $3072R\Lup$
cycles since each $\rho\le2\delta_{uv}$. Every other cycle inspects
one frame or one physical row. Within each search the inspections are
consecutive. Other searches and waits are gaps in that stream.

There are at most $2(8h)$ head and light-exit demands. For $c=1$,
Lemma~\ref{lem:streams} supplies $O(h^2\Lids)$ head inspections.
Otherwise Lemma~\ref{lem:joint} supplies $O(ch^2\ell\Lids)$ frames
for $O(\ell)$ radii. The heavy supports are disjoint sets of size
at least $c$ in a union of size at most $7t$, so
Lemma~\ref{lem:streams} gives $O((t^2/c)\Lids)$ physical inspections.
An unfinished route exceeding the sum of these budgets would violate
a scan bound on a prefix. Appendix~\ref{app:ordered-schedules}
specifies a polynomial horizon and the exact cycle count. Stations
run this fixed schedule. The searches only trace successful receptions.

\emph{Evidence at the endpoint.}
Each head receiving a heavy hop forwards its preparatory tags
along its suffix. A relay in $Y(P)$ whose original lacks a tag at the
endpoint was missed by every heavy receiver to which it has an arc.
At most $8h$ receivers miss at most
$\lfloor t/(32(h+1))\rfloor$ labels each, so at most $t/4$
members of $Y(P)$ are missing. Now follow a copy from the first
head along the whole path. Each indirect reception contributes all
relay originals on one realizing route. These routes are pairwise
relay-disjoint, so their distinct owners have total weight at least
$\sum_{uv\in P}\delta_{uv}$. All paths use the same schedule, and
every transmission carries the sender's entire inventory. The
guarantees therefore hold simultaneously.
\end{proof}

\subsection{Path-length doubling and choice of parameters}\label{sec:doubling}

\paragraph{Three-budget induction.}
Fix a trial satisfying the assumptions of Lemma~\ref{lem:quotientpass}.
At scale $j$ we maintain
\eqref{eq:pathcaps} for every forward-shortcut-free path in $Q[X]$
of at most $j$ arcs. The population cap gives $|Y(P)|\le D$ throughout. For $j=1$, the incoming caps bound the
union of two closed head neighborhoods by $6h$ and the one possible
heavy exit by $\min\{3t,D\}$. The pending-route invariant and the
pending relay path bound give hop cost less than $R$. These
initial bounds establish all three budgets.

Let $j_*$ be the first power of two at least $\max\{1,h-1\}$. At each
scale $j=1,2,4,\ldots,j_*$, run the probe and pass of
Lemma~\ref{lem:quotientpass} with the ledger fixed. Freeze the resulting
inventories, exhaust the three cleanup tests (head count $h$,
tagged-relay count $t$, and relay weight $R$), and absorb.
Consider a surviving path $P$ of at most $j$ arcs. Its hops, costs,
and supports were the same during the pass, and its contender
unions can only shrink. Under the new ledger the endpoint snapshot
fails all three tests, since absorption can only remove more owners.
Combined with the evidence in Lemma~\ref{lem:quotientpass}, these
failures give the following bounds.
\begin{enumerate}
 \item \emph{Quotient contention.} $|U(P)|<h$, since every surviving
       head contender is represented in the endpoint snapshot.
 \item \emph{Exit contention.} $Y(P)\subseteq L_{\rm tag}\cap\reach$.
       Its members are pending by absorption. The snapshot misses at
       most $t/4$ of their tags and contains fewer than $t$ distinct
       pending tagged owners. Hence $|Y(P)|<5t/4$.
 \item \emph{Relay traversal.} If any relay on a realizing route
       had been published, absorption would have published the head
       starting that hop. This head survives, so all those relays
       remain pending. Their distinct originals in the snapshot
       have weight at least $\sum_{uv\in P}\delta_{uv}$ and less
       than $R$ by the failed weight test.
\end{enumerate}
For a surviving shortcut-free path with $j+1$ to $2j$ arcs, split
at the head after arc $j$. The two subpaths share that head, cover
both contender unions, and partition the hop costs. Shorter paths
already satisfy the bounds. Thus the respective
quantities are bounded by $2h,5t/2,2R$, establishing~\eqref{eq:pathcaps}
at scale $2j$.

After the last cleanup, a shortcut-free path with at least $h$
heads would have a prefix $P$ of $h-1\le j_*$ arcs with
$|U(P)|\ge h$, a contradiction even for $h=1$. Hence after
$O(\log(2h))$ scales every surviving shortcut-free path is covered.

\paragraph{Completing the trial.}
Run one final probe and pass. Trace a simple path from a pending
head $u$ to $r$, stopping at the first published station. Its
pending heads form a quotient walk ending at some $v$, possibly
$u$. A shortest quotient path from $u$ to $v$ has no forward
shortcut, so the pass delivers $u$'s original to $v$. Exact seeding
and a sweep cover any remaining pending relay suffix, of weight
less than $R$. Lemma~\ref{lem:frontier} with $S_f=\cert$ and
$Z=\pending$ collects the frontier packets and publishes the heads.
Now each remaining owner reaches the frontier along a simple
pending relay path of weight less than $R$. A sweep and one more
collection finish the trial.

\paragraph{Round accounting.}
Each successful cleanup iteration publishes distinct new owners.
The three tests therefore succeed at most $\lfloor B/h\rfloor$,
$\lfloor D/t\rfloor$, and $\lfloor W/R\rfloor$ times, respectively,
over the whole trial. Multiple tags on one record give one charge.

The pass term $J_H\ge h^2$ also covers exact seeding. With
$d_N=\Lup/\ell\ge1$, the operations in Appendix~\ref{app:trial-estimates}
give the trial cost
\begin{equation}\label{eq:arccost}
\begin{split}
 O\Bigl(d_N^2\bigl[&
 n\ell^2\lambda_0+\ell^2\bigl(B+t\sqrt B+t(1+h)+R+J_H+t^2/c\bigr)\\
 &+n\ell\lambda_0(B/h+D/t+W/R)\bigr]\Bigr).
\end{split}
\end{equation}

\paragraph{Choosing the contention thresholds.}
For fixed $h,t$, first balance the selector terms by choosing
$c=\lceil t/(h\sqrt\ell)\rceil$, so $1\le c\le t$. If $c=1$,
every indirect hop is heavy and
$\ell^2(J_H+t^2/c)=(h^2+t^2)\ell^2\le2ht\ell^{5/2}$.
Otherwise $c_*\le c\le2c_*$ for $c_*=t/(h\sqrt\ell)>1$, giving
$c h^2\ell^3\le2ht\ell^{5/2}$ and $t^2\ell^2/c\le ht\ell^{5/2}$.
The resulting selector scale is $ht\ell^{5/2}$. Equating it with each
of the two count-based publication charges gives
$h_0^2t_0=nB\eta$ and $h_0t_0^2=nD\eta$, where
$\eta=\lambda_0/\ell^{3/2}$. Solving and rounding up gives
\begin{equation}\label{eq:thresholds}
 h=\left\lceil(nB^2\eta/D)^{1/3}\right\rceil,\quad
 t=\left\lceil(nD^2\eta/B)^{1/3}\right\rceil,\quad
 c=\left\lceil\frac{t}{h\sqrt\ell}\right\rceil .
\end{equation}
Since $t_0/h_0=D/B$ and $t_0^3\le n^3\eta\le n^3$, rounding
preserves $1\le h\le t\le n$. At the unrounded roots all three terms
equal $(n^2BD)^{1/3}\ell^{3/2}\lambda_0^{2/3}$.
Rounding up only decreases the publication charges and adds
$O(n\ell^2\lambda_0)$ to the selector bound
(Appendix~\ref{app:trial-estimates}). The probes fit because
$t(1+h)\le2ht$, $B\le n$, and
$h\sqrt\ell\ge(n/D)^{1/3}B^{2/3}\lambda_0^{1/3}\ge\sqrt B$.
Up to the factor $d_N^2$, the cost becomes
\begin{equation}\label{eq:balanced-trial}
 O\!\left(n\ell^2\lambda_0+(n^2BD)^{1/3}\ell^{3/2}\lambda_0^{2/3}
     +R\ell^2+\frac{n\ell\lambda_0 W}{R}\right).
\end{equation}

\paragraph{The arc-sensitive branch.}
For $n\le M\le2n^2$ and $1\le K\le n$, take $D=n$ and
$B=\min\{n,\lceil M/K\rceil\}\le2M/K$. If $M\ge m$, then
$b\le B$ and $W=O(KM)$ by~\eqref{eq:class} and~\eqref{eq:relayweight}.
Balancing $R\ell^2$ against $n\ell\lambda_0 KM/R$ gives
$R_0=\sqrt{nKM\lambda_0/\ell}$. In~\eqref{eq:balanced-trial}
the contention and relay terms then balance when
\[
 n(M/K)^{1/3}\ell^{3/2}\lambda_0^{2/3}
   =\sqrt{nKM}\,\ell^{3/2}\lambda_0^{1/2}
 \quad\Longleftrightarrow\quad K^5=n^3\lambda_0/M .
\]
At $K_0=(n^3\lambda_0/M)^{1/5}$, either side equals
$\Phi(M)=n^{4/5}M^{2/5}\ell^{3/2}\lambda_0^{3/5}$.
The trial uses
\begin{equation}\label{eq:density-parameters}
\begin{aligned}
 K&=\lceil K_0\rceil, & B&=\min\{n,\lceil M/K\rceil\}, & D&=n,\\
 h&=\lceil(B^2\eta)^{1/3}\rceil, & t&=\lceil(n^3\eta/B)^{1/3}\rceil,
 & c&=\left\lceil\frac{t}{h\sqrt\ell}\right\rceil,\\
 R&=\max\{\kappa^2,\lceil R_0\rceil\}, &
 R_0&=\sqrt{nKM\lambda_0/\ell}, & \eta&=\lambda_0/\ell^{3/2}.
\end{aligned}
\end{equation}
Here $\kappa$ is the least power of two at least $4K+1$, and $R_0$
uses the rounded $K$. Appendix~\ref{app:trial-estimates} proves
$w_{\max}\le\kappa^2\le R\le600R_0$. Since $K_0\le K\le2K_0$
and $n\ell^2\lambda_0=O(\Phi(M))$, each trial with $M\ge m$
finishes in $O(d_N^2\Phi(M))$ rounds, uniformly in $M$.

\begin{proof}[Proof of Theorem~\ref{thm:arc}]
\emph{Removing the density cap.} Interleave the general protocol of
Theorem~\ref{thm:general} and the arc-sensitive trials on alternate
rounds, with separate clocks and ledgers. In the arc-sensitive branch,
try $M_i=2^in$ through the first estimate at least $n^2$.
Let $T_{\rm fix}(M_i)$ be the sum of the fixed operation lengths, including
one negative iteration per cleanup (Appendix~\ref{app:trial-estimates}).
With parameters from~\eqref{eq:density-parameters}, allocate
\[
 T_i=T_{\rm fix}(M_i)+2(1+\lambda_0)\tau(n)
 \left(\lfloor B/h\rfloor+\lfloor D/t\rfloor+
                    \lfloor80KM_i/R\rfloor\right)
\]
branch rounds. The added windows cover all successes when
$M_i\ge m$, since $W\le80KM_i$.

Phase changes depend only on public clocks and
completed announcements. An unfinished trial discards any partial
window at the deadline. A trial ending with an incomplete ledger
idles until then. In either case all stations restart from their
originals. Even for $M_i<m$, tags and paths come from real receptions,
and each completed announcement reaches everyone. Thus a low estimate
can delay completion but cannot cause a false declaration of success.

Let $i_*$ be the first index with $M_*=M_{i_*}\ge m$.
Then $M_*\le2m$ and the trial completes by its deadline. The numerical bound
$T_i\le b_0d_N^2\Phi(M_i)$ holds for every estimate with a uniform
constant $b_0$, since it uses the public weight allowance $80KM_i$.
As $\Phi(M_i)/\Phi(M_*)=2^{-2(i_*-i)/5}$, we get
\[
 \sum_{i=0}^{i_*} T_i
 \le \frac{b_0d_N^2\Phi(M_*)}{1-2^{-2/5}}
 =O(d_N^2\Phi(m)).
\]
Stop when either branch commits a full ledger, which certifies delivery
to all stations. Interleaving doubles the faster branch's time, and
$d_N=O(1)$, giving $O(\min\{G(n),\Phi(m)\})$.
\end{proof}

\section{Consequences and scope}\label{sec:discussion}

\subsection{Dependence on the arc surplus}\label{sec:surplus}

Strong connectivity accounts for one incoming arc per station.
Charging the remaining relay weight to the surplus refines both
the weight bound and the population caps.

\begin{corollary}[Arc-surplus bound]\label{cor:surplus}
For $x\ge0$, write
$\Psi(x)=n\ell^2\lambda_0+(nx)^{3/5}\ell^{3/2}\lambda_0^{3/5}$.
In the same model, deterministic gossiping takes $O(\Psi(m-n))$
rounds without knowing $m$.
In particular, the bound is nearly linear for
$m-n=O(n^{2/3})$.
\end{corollary}

Appendix~\ref{app:auxiliary} uses~\eqref{eq:tag-cap} and the refined
weight bound $W=O(n+K(m-n))$ in the same trial analysis. The public
restart schedule also covers $m=n$.

\subsection{Designated sources}

Let $S$ consist of $k\ge1$ stations whose local source flags are set,
and let $T$ be the recipients. The choices $S=T$ and $T=V$ give
many-to-many multicast and multi-broadcast, respectively.

\begin{corollary}[Designated-source dissemination]\label{cor:designated}
In the model of Section~\ref{sec:model}, deterministic
dissemination delivers the $k$ records from $S$ to $T$
without knowing $k$ or $m$. The round bound is
\[
 \Ot\bigl(\min\{n\sqrt{k},n^{4/3},n^{4/5}m^{2/5},
                         n+(n(m-n))^{3/5}\}\bigr).
\]
\end{corollary}

Appendix~\ref{app:auxiliary} combines sparse reporting~\cite{xin} with
our gossiping protocols to deliver all source records to every station.

\paragraph{Scope.}
Appendix~\ref{app:degree-profile} gives nearly linear gossiping on
a family of linear diameter with $\Theta(n^{3/2})$ arcs.
Appendix~\ref{app:selector-lower} bounds the length of a fixed
schedule for ordered isolation. Its argument does not give a lower
bound for adaptive gossiping. Improving the unrestricted
$\Ot(n^{4/3})$ worst-case round bound remains open.

\section*{Disclosure of AI use}
The research problem, core ideas, and algorithmic designs were developed
by the author. OpenAI ChatGPT assisted with the proofs in
Sections~\ref{sec:model}--\ref{sec:discussion} and the appendices.
It proposed the paired quotient probe, the head-only case, relay
interleaving, the surplus analysis, and the fixed-selector lower bound.
It also assisted with examples, round accounting, computational checks,
literature review, editing, and typesetting. The author is responsible
for the work and references.

\appendix
\section{Degree and route profiles}\label{app:degree-profile}

\paragraph{Quotient density.}
Take $K=\Theta(n^{2/5})$ and $b=\Theta(n^{3/5})$
heads $u_i$. Give each head $2K+2$ in-neighbors from
a common pool of $2K+2$ vertices and an arc to a private
relay $y_i$. Add arcs $y_i\to y_{i-1}$ for $i>1$, arcs
from $y_1$ to every head, and a spanning directed cycle.
Place the referee outside these groups. For large $n$,
the trial's probe classifies exactly the $u_i$ as heads.
The $\Theta(n)$ physical arcs give $b(b-1)$ quotient arcs. This is
why Section~\ref{sec:caps} derives a separate incoming cap for $Q$.

\paragraph{Comparison by density.}
For $m=\Theta(n^\gamma)$, $1\le\gamma\le2$, compare
$\min\{4/3,3(1+\gamma)/5\}$ with
$\min\{4/3,4/5+2\gamma/5\}$. Their difference is $(\gamma-1)/5$
for $1\le\gamma\le11/9$, $8/15-2\gamma/5$ for
$11/9\le\gamma\le4/3$, and zero thereafter. Thus the gain peaks
at $2/45$ for $\gamma=11/9$.
This density can coexist with maximum indegree $n-1$.
On a directed cycle, add a complete digraph on
$\lceil n^{11/18}\rceil$ vertices and all incoming arcs
to one of those vertices.

\paragraph{Degree and route parameters.}
Let $\mathcal K$ be the powers of two at most $\sqrt n$.
For $K\in\mathcal K$, let $H_K$ contain vertices of full
indegree greater than $K$, and put
$L_K=V\setminus H_K$ and $q_K(v)=|\inn(v)\cap L_K|$.
Use the nominal relay weight
$p_K(v)=\min\{K(1+q_K(v)),(1+q_K(v))^3\}$ and set
\[
 \begin{aligned}
 b_K&=\max\{1,|H_K|\},\\
 d_K&=\max\left\{b_K,\left|\bigcup_{v\in H_K}
                   (\inn(v)\cap L_K)\right|\right\},\\
 Z_K&=\sum_{v\in L_K}p_K(v).
 \end{aligned}
\]

For the route quantities, remove the minimum-identifier station $r$
because its record is published when a trial begins.
Let $M_K$ be the maximum nominal relay weight in
$L_K\setminus\{r\}$, and let $\Delta_K$ be the greatest
finite nominal receiver-weight distance in its induced
digraph, excluding the start vertex's weight.
Form the quotient on $H_K\setminus\{r\}$ through these
relays. Give a direct hop cost zero and an indirect hop
the minimum sum of nominal weights on a realizing relay
route. Let $\Gamma_K$ be the greatest total hop cost of a
forward-shortcut-free quotient path. Empty maxima are zero.
Set $A_K=M_K+\Delta_K+\Gamma_K$.

\begin{corollary}[Degree and route profile]\label{cor:degree-profile}
For $K\in\mathcal K$, put
\[
 \begin{split}
 F_K={}&n\ell^2\lambda_0+(n^2b_Kd_K)^{1/3}\ell^{3/2}\lambda_0^{2/3}\\
      &+\min\{\sqrt{nZ_K}\,\ell^{3/2}\lambda_0^{1/2},A_K\ell^2\}.
 \end{split}
\]
Deterministic gossiping takes $O(\ell^2\min_{K\in\mathcal K}F_K)$
rounds in the model of Section~\ref{sec:model}, without knowing
the profile.
\end{corollary}

\begin{proof}
The degree profile uses exact indegrees, so we first implement its
partition locally. Half-probe from all stations, including the
referee. A station hearing more than $K$ distinct senders
has indegree greater than $K$. Every other station has
indegree at most $2K$ and learns its exact indegree in a
strong selector of cap $2K+1$ on all stations, which covers
its closed in-neighborhood. The two probes
cost $O((n+K^2)\Lids)=O(n\Lids)$. The heads are therefore
$H_K\setminus\{r\}$ and the relays are $L_K\setminus\{r\}$.
They satisfy the trial's relay indegree cap of $2K$.

The populations of heads and relay owners eligible for tags are
bounded by $b_K$ and $d_K$, respectively. As $L\subseteq L_K$, the
cap at relay $v$ is $O(1+q_K(v))$. The interleaved relay schedules
in the proof of Corollary~\ref{cor:surplus} give $w(v)=O(p_K(v))$,
so $W=O(Z_K)$ and $w_{\max}=O(K^2)=O(n)$.
Indeed, removing the referee can only decrease the relay indegree.
Since $k(v)\le4(1+q_K(v))$ and $\kappa\le10K$, we have
\[
 w(v)\le\min\{40K(1+q_K(v)),64(1+q_K(v))^3\}\le64p_K(v).
\]

\paragraph{Trials with short relay routes.}
Short relay routes allow a trial using the count tests and a direct
travel bound. Set $C_w=64$. For $R>C_w A_K$, omit relay-weight pruning and
the weight test in later cleanups. The maximum weight $M_K$ and
relay distance bound $\Delta_K$ control initialization and travel to
the frontier, while $\Gamma_K$ bounds the cost along shortcut-free
quotient paths.
The referee is excluded from both classes, and only heads can be
published by the seeding cleanup, so there are no published relays at
the initial absorption.
A head can reach any relay accessible from it within exact
seeding and a sweep of weight $R$. Take its first relay hop
and a shortest remaining relay route, of nominal total
weight at most $M_K+\Delta_K$. The actual shortest
distance is therefore at most $C_w(M_K+\Delta_K)<R$.
The distance sweep stores it and the head's original.
After this initialization, every finite entry certifies reachability
and retention of the corresponding original, exactly as in the weighted
trial. Later absorptions therefore restore the pending-route invariant
without requiring weight pruning.

Every shortcut-free path in $Q[X]$ is shortcut-free in $Q$,
since a shortcut between two vertices of the path survives an
induced restriction. Each hop's actual cost is at most
$C_w$ times its nominal cost, so the path costs at most
$C_w\Gamma_K<R$. The weight budget in~\eqref{eq:pathcaps}
therefore holds throughout. After each cleanup that can publish
relays, a single absorption restores the pending-route invariant.
The two count tests use frozen inventories as before. The count
budgets double as in Section~\ref{sec:doubling}, and $\Gamma_K$
bounds travel directly at every scale.

To complete the trial, use the final pass to carry each head
original to the last head on its pending prefix. If that head has an
arc to the published set, it is already a frontier sender. Otherwise
exact seeding and a shortest relay route reach the last pending relay
within budget $R$. All relays on the replacement route are pending
by absorption. Collect these frontier packets and publish the heads.

For each remaining relay, take a path to the first published vertex.
Replace its pending prefix by a shortest relay route to the same
frontier sender. Its receiver weight is at most $C_w\Delta_K$.
If the replacement encounters a published relay, truncate it just
before the first such encounter. In either case a sweep brings the
original to a frontier sender for the final collection. The trial
therefore satisfies~\eqref{eq:balanced-trial} without the $W/R$
publication charge.

\paragraph{Public budget search.}
Start with the public time scale $T=n\ell^2\lambda_0$ and
double it up to the first value at least $C_1n^2\ell^2\lambda_0$
for a large fixed $C_1$. At each scale, try every $K\in\mathcal K$
and every $B$ in the powers of two up to $n$, together with $n$.
Set $R=\max\{\kappa^2,\lceil T/\ell^2\rceil\}$. Since
$K^2\le n$ and $T=O(n^2\ell^2\lambda_0)$, this gives
$R\ell^2=O(T)$ and $R=O(n^2\lambda_0)$, a fixed polynomial bound. For each $B$ take the
largest integer $D\in[B,n]$ satisfying
$(n^2BD)^{1/3}\ell^{3/2}\lambda_0^{2/3}\le T$.
Skip the pair if there is no such $D$. Try both versions
with~\eqref{eq:thresholds}, deadline
$\lceil C_2d_N^2T\rceil$, and the restart rule of
Theorem~\ref{thm:arc}.

Fix any $K$ and round $b_K$ up to an enumerated cap
$B\le2b_K$. Let $D'=\max\{B,d_K\}\le n$. As $b_K\le d_K$,
$BD'\le4b_Kd_K$. Thus if $T$ is at least a sufficiently large
constant times $F_K$, then $D'$ is feasible in the public budget
search, so the chosen $D$ is at least $D'\ge d_K$. If the minimum in $F_K$ uses $Z_K$, then $T$ is at least a constant
times $\sqrt{nZ_K}\ell^{3/2}\lambda_0^{1/2}$. Because $R\ge T/\ell^2$,
we have $n\ell\lambda_0 W/R=O(nZ_K\ell^3\lambda_0/T)=O(T)$.
If the minimum uses $A_K$, then $R>C_w A_K$ for a sufficiently large
constant multiplying $F_K$, and the short-route trial applies. In both cases
\eqref{eq:balanced-trial} gives completion by the
deadline. The budget range suffices because $K^2\le n$, hence
$Z_K=O(nK^2)=O(n^2)$ and the weight alternative in $F_K$ is
$O(n^{3/2}\ell^{3/2}\lambda_0^{1/2})$. The setup and count terms
are also $O(n^2\ell^2\lambda_0)$.
There are $O(\ell^2)$ trials per scale.
Summing their deadlines geometrically to the first such
scale gives the bound, using $d_N=O(1)$.
\end{proof}

For example, add all missing arcs into one hub on a
directed cycle. For $K=1$, the profile has $b_K=1$,
$d_K\le n$, and $Z_K=O(n)$, giving $\Ot(n)$ rounds at
$m=2n-2$.

For a denser family, take the largest dyadic $K\le\sqrt n$
and choose $K/2$ consecutive vertices of a directed cycle.
Add all arcs from these vertices to the others, and all
arcs from $K+1$ of the others into this first group.
For sufficiently large $n$, the first group is $H_K$.
All other vertices have full indegree at most $K/2+1\le K$
and have relay indegree at most one. Thus
$b_K,d_K=O(\sqrt n)$ and $Z_K=O(n)$, yielding $\Ot(n)$
rounds on this $\Theta(n^{3/2})$-arc family.

For a short-route example, take the largest dyadic
$K\le\sqrt n$ and a $(K/2)\times(K/2)$ grid. Join distinct
grid vertices sharing a coordinate by arcs in both
directions. Add a directed cycle through one grid vertex
and all vertices outside the grid. For large $n$, every
vertex has indegree at most $K$, so $H_K$ is empty.
Deleting the referee leaves the grid with diameter at most two,
since two vertices in different rows and columns have two internally
disjoint routes of length two. A reachable pair needs at most two
grid hops and at most $n$ cycle hops, at most one of which enters the
grid. Grid vertices weigh $O(K^2)$ and the rest weigh $O(1)$.
Thus $M_K+\Delta_K=O(n+K^2)$ and $\Gamma_K=0$, giving $\Ot(n)$
rounds for every placement of the referee.
The grid supplies $\Theta(n^{3/2})$ arcs, and the long
cycle segment gives linear diameter.
At this $K$, $Z_K=\Theta(n^2)$ because $\Theta(n)$ grid
vertices have weight $\Theta(K^2)$. For each smaller dyadic
threshold, all grid vertices are heads for sufficiently large
$n$, so the count term alone is $\Omega(n^{4/3})$.
The route term gives the nearly linear bound on this family.

\section{A lower bound for fixed ordered isolation}\label{app:selector-lower}

Lemma~\ref{lem:selector-lower} concerns the fixed-row primitive of
Lemma~\ref{lem:streams}. The scheduler may know the contender set, but fixes all
rows before it learns the ordered demands. The bound applies even
with zero gaps. It gives no lower bound on gossiping protocols
that choose future transmissions from their reception histories.

\begin{lemma}\label{lem:selector-lower}
Fix a contender set $S$ of $k$ labels and integers
$1\le s\le k$ and $1\le q\le\lfloor k/s\rfloor$.
Suppose a fixed row sequence can serve every ordered list
of $q$ pairwise disjoint $s$-element demands in $S$.
Then it has at least
\[
 \sum_{i=1}^{q}(k-is+1)
   =q(k+1)-\frac{s q(q+1)}2
\]
rows. In particular, serving all such lists of length
$\lfloor k/s\rfloor$ takes $\Omega(k^2/s)$ rows for
$s\le k/2$.
\end{lemma}

\begin{proof}
Project each row to its isolated label in $S$, if it has one.
A demand is served when one of its labels appears after the preceding
demand's match. By induction on the prefix length, matching each
demand at its first available row minimizes the finishing row of
every prefix.

Choose the demands in order. After the first $i-1$
matches there are $k-(i-1)s$ unused labels. Order them
by their next singleton row, with missing labels last.
Take the last $s$ as demand $i$. If all $s$ are missing,
extend these demands to a full list, which the schedule
fails to serve. Otherwise, the first match for demand $i$
comes after at least $k-is$ distinct unused labels have
already occurred. These labels each require a row, so
this match advances the scan by at least $k-is+1$ rows.
Summing over the demands proves the bound.
For $q=\lfloor k/s\rfloor$ and $s\le k/2$, we have
$q\ge k/(2s)$ and $s(q+1)\le k+s$, giving at least
$qk/4$ rows.
\end{proof}

For singleton demands with $q=k$, the bound is $k(k+1)/2$.
With zero gaps and one specified contender set, the bound already
matches the polynomial dependence on $k,s$ of the universal
fixed schedules in Lemma~\ref{lem:streams}. When the schedule can
depend on the demand list, one singleton row per demand suffices.

\section{Further dissemination bounds}\label{app:auxiliary}

\begin{proof}[Proof of Corollary~\ref{cor:surplus}]
The surplus bound follows from the smaller head and tag populations
and a relay schedule that assigns constant weight to relays of
indegree at most one in $G[L]$. Write $\sigma=m-n$ and consider a trial with integer estimate
$\max\{1,\sigma\}\le S\le2n$. Define
\[
 K_s=(nS\lambda_0)^{1/5},\quad K=\lceil K_s\rceil,\quad
 B=\min\{n,\lceil S/K\rceil\},\quad D=\min\{n,2S\}.
\]
Since $n\ge2$, $1\le S\le2n$, and $1\le\lambda_0\le\ell\le n$,
$1\le K_s\le n$ (indeed $nS\lambda_0\le2n^3\le n^5$).
Thus $K_s\le K\le\min\{n,2K_s\}$. The integer $S$ and $K\ge1$
imply $1\le B\le D\le n$. Equations~\eqref{eq:class}
and~\eqref{eq:tag-cap} give $b\le B$ and
$|L_{\rm tag}|\le\min\{n,(1+1/K)\sigma\}\le D$.

\emph{Refined relay weights.}
Interleave the periodic relay stream of Section~\ref{sec:relays} with
one that assigns each dyadic cap $k$ to slots $j\equiv k\pmod{2k}$.
Within this second stream the slot sets have distinct two-adic
valuations. Any $2k\cdot128k^2\Lup=256k^3\Lup$ consecutive slots
contain a full cap-$k$ period. Alternating streams gives each half
the slots. Thus a transmission into $v$ succeeds within
$512w(v)\Lup$ relay slots from any start, where
$w(v)=\min\{\kappa k(v),k(v)^3\}$. Use these weights in every relay operation, including
pruning, distance computation, and the ordered pass. Those arguments
use only positivity and the per-arc transfer guarantee.
Write $d_v=\indeg_{G[L]}(v)$. If $d_v=0$, then $k(v)=1$.
If $d_v=1$, then $k(v)\le4$. Otherwise $k(v)\le4(d_v+1)\le12(d_v-1)$
and $\kappa\le10K$. Hence
\[
 w(v)\le
 \begin{cases}64,&d_v\le1,\\120K(d_v-1),&d_v\ge2.\end{cases}
\]
For every relay, $\max\{0,d_v-1\}\le\indeg_G(v)-1$, since the
original graph is strongly connected. Summing over the relays yields
$\sum_{v\in L}\max\{0,d_v-1\}\le\sigma$ and
\[
 W\le64n+120K\sigma\le120(n+KS),\qquad w_{\max}\le\kappa^2.
\]
The last inequality follows from $k(v)\le\kappa$ and also holds for
$L=\varnothing$.

\emph{Balancing the trial.}
Use the rounded thresholds in~\eqref{eq:thresholds}, and set
\[
 R_s=\sqrt{n(n+KS)\lambda_0/\ell},\qquad
 R=\max\{\kappa^2,\lceil R_s\rceil\}.
\]
The unrounded radius balances $R_s\ell^2$ and
$n\ell\lambda_0(n+KS)/R_s$. We have $R_s\ge1$, and
\[
 \frac{K^2}{R_s}\le K^{3/2}\sqrt{\frac{\ell}{nS\lambda_0}}
 \le\frac{2^{3/2}\sqrt\ell}{(nS\lambda_0)^{1/5}}=O(1),
\]
since $S,\lambda_0\ge1$ and $\ell\le4n^{2/5}$ (see
Appendix~\ref{app:trial-estimates}). In fact $K^2/R_s\le2^{5/2}$.
Using $\kappa\le10K$ and $\lceil R_s\rceil\le2R_s$ gives
$\max\{w_{\max},R_s\}\le R\le600R_s$. As $K\le n$ and $S\le2n$,
$R_s=O(n^{3/2})$, so the surplus trial also satisfies the polynomial
radius condition of Lemma~\ref{lem:quotientpass}.
The two radius terms in~\eqref{eq:balanced-trial} are thus
$O(\sqrt{n(n+KS)}\ell^{3/2}\lambda_0^{1/2})$.
For the count term, $B\le1+S/K$ and $D\le2S$ give
\[
 \begin{aligned}
 (n^2BD)^{1/3}
 &\le (2n^2S)^{1/3}+(2n^2S^2/K)^{1/3}\\
 &\le 4^{1/3}n+2^{1/3}(nS)^{3/5}\lambda_0^{-1/15},\\
 \sqrt{n(n+KS)}
 &\le n+\sqrt{nKS}\\
 &\le n+\sqrt2\,(nS)^{3/5}\lambda_0^{1/10}.
 \end{aligned}
\]
The two terms that depend on the degree threshold,
$n^{2/3}S^{2/3}K^{-1/3}\ell^{3/2}\lambda_0^{2/3}$ and
$\sqrt{nKS}\ell^{3/2}\lambda_0^{1/2}$, are equal at $K=K_s$.
Substitution in~\eqref{eq:balanced-trial} bounds both by a constant
times $(nS)^{3/5}\ell^{3/2}\lambda_0^{3/5}$. The remaining terms
are $O(n\ell^2\lambda_0)$. This gives
\[
 T_{\mathrm{trial}}=O\!\left(d_N^2\left[n\ell^2\lambda_0+
 (nS)^{3/5}\ell^{3/2}\lambda_0^{3/5}\right]\right)
 =O(d_N^2\Psi(S)).
\]
Appendix~\ref{app:trial-estimates} makes the constants uniform over
these windows and thresholds. The public deadline can therefore use
$\Psi(S)$ at every estimate $S$.

\emph{Removing the surplus cap.}
Let $A_s=n^{2/3}\ell^{5/6}\lambda_0^{2/3}$, the positive solution
of $(nA_s)^{3/5}\ell^{3/2}\lambda_0^{3/5}=n\ell^2\lambda_0$.
Start at $S_0=\min\{n,\lceil A_s\rceil\}$ and try
$S_i=2^iS_0$ through the first value at least $n$.
All estimates lie in $[1,2n]$. Allocate
$\lceil b_s d_N^2\Psi(S_i)\rceil$ rounds for a sufficiently large
fixed constant $b_s$, using the common restart rule of
Theorem~\ref{thm:arc}. Throughout, interleave the density branch of
that theorem with the surplus branch on separate clocks and ledgers.
The surplus branch idles once its estimates are exhausted. Stop on the
first committed full ledger. No station tests whether its cap is valid.
Since $A_s\ge1$, we have $S_0\le\lceil A_s\rceil\le2A_s$.
The initial deadline is therefore $O(d_N^2\Psi(0))$.
If $S_0<n$, then $S_i\ge A_s$ and the surplus term dominates the
baseline for every $i$. Up to any index $j$,
\[
 \sum_{i=0}^j\Psi(S_i)
 \le \frac{2(nS_j)^{3/5}\ell^{3/2}\lambda_0^{3/5}}{1-2^{-3/5}}.
\]
The same $O(\Psi(S_j))$ bound is immediate if $S_0=n$ (one trial).
Ceilings of the deadlines increase the sum by at most a constant
factor, since $d_N^2\Psi(S_i)\ge1$.
For $\sigma\le n$, the first valid estimate is either $S_0$ or
a later estimate of at most $2\sigma$. Its deadline and the preceding trials
therefore take $O(d_N^2\Psi(\sigma))$ rounds, including $\sigma=0$.
If $\sigma>n$, the density branch supplies the guarantee. Since
$m=n+\sigma\le2\sigma$,
\[
 n^{4/5}m^{2/5}\le2^{2/5}(n\sigma)^{3/5}(n/\sigma)^{1/5}
 \le2^{2/5}(n\sigma)^{3/5}.
\]
The density branch thus finishes within $O(\Psi(\sigma))$ rounds,
even if all surplus trials have been exhausted. Interleaving costs
only a constant factor, and $d_N=O(1)$ in the model.
Finally, if $\sigma=O(n^{2/3})$, then $(n\sigma)^{3/5}=O(n)$,
so $\Psi(\sigma)=O(n\ell^2\lambda_0)$ as claimed.
\end{proof}

\paragraph{Residual completion.}
Suppose a nonempty certified ledger and its archived paths are
available, with $a\ge1$ originals pending. In the proof of
Theorem~\ref{thm:general}, use $a$ as the initial sender cap and
charge at most $a/h$ threshold publications. For $1\le h\le a$,
the passes take $O(h^2\Lids\log(2a))$ rounds. There is also a
one-pass option. A cap-$a$ permutation selector carries every
pending original to a frontier sender, and Lemma~\ref{lem:frontier}
collects them. In the first option, balance $h^2\Lids\log(2a)$ against
$a\blen(n)/h$ at
$h_0=(an\lambda_0/\log(2a))^{1/3}$. The first option has variable
cost $O(\Lids h_0^2\log(2a))$ when $h_0\le a$, since $h_0\ge1$
and rounding up costs a constant factor. Use it only if
$h_0^2\log(2a)<a^2$, which implies $h_0<a$. Otherwise choose the
single pass. The public value $a=n-|\cert|$ determines this choice.
Initialization costs $O(a\ell\Lids)$ and the negative tests and
frontier collection take $O(\blen(n)\ell)$. The additional cost is
\[
 O\left(\blen(n)\log(2n)+\Lids
 \min\left\{a^2,(an)^{2/3}\lambda_0^{2/3}
                            (\log(2a))^{1/3}\right\}\right).
\]

\begin{proof}[Proof of Corollary~\ref{cor:designated}]
The sparse-reporting protocol of~\cite{xin} reduces the number of
pending sources by spreading each isolated original to many
inventories. Elect the referee by common OR queries, initialize an
empty source ledger, and count genuine source records in cleanup. For a
cap $s$ on pending sources, run a partial selector with
$\lfloor s/4\rfloor$ omissions. In each row, selected
pending sources seed their originals for an
$O(\blen(z))$-round witness window, where
$z=\lceil n/\sqrt{s}\rceil$. Stations retain any received
originals in their inventories. In a row that isolates a source,
its record is the sole seed payload, so it has at least $z$
holders by Lemma~\ref{lem:witness}.

Freeze the inventories. Clean up at threshold
$g=\lceil sz/(4n)\rceil$, with at most $\lceil4n/z\rceil$
positive iterations. Suppose the cap $s$ was valid at the start of the phase and more than
$\lfloor s/2\rfloor$ sources remain at a cleanup test. All but at most
$\lfloor s/4\rfloor$ of these surviving sources were isolated in some
row, so more than $s/4$ of them have at least $z$ holders in the frozen
inventories. Averaging the more than $sz/4$ surviving station--record
pairs over $n$ stations gives an inventory with at least $g$ pending
source records. Thus a negative test implies that at most $\lfloor s/2\rfloor$
sources remain. If the positive-iteration limit is reached instead,
$\lceil4n/z\rceil g\ge s$ distinct publications have exhausted the cap. For $1\le s\le2n$, we have $1\le z\le n$ and $sz=O(n\sqrt{s})$
(the rounding term $s$ is absorbed). The positive-iteration cap
costs $\Ot(n^2/z+n)$, including its announcements. Thus the phase costs
$\Ot(sz+n^2/z)=\Ot(n\sqrt{s})$.

Try powers of two up to the first at least $n$. For each guess, run
phases at successively halved caps down to one, retaining the committed
source ledger. Then use a common OR of pending-source flags to test
completion. Since the ledger contains only committed publications,
every station can evaluate its own pending-source flag, and
a negative OR is a common certificate that all source records are known.
A low guess may leave too many pending sources, but every
publication remains genuine. The first guess at least $k$ suffices
because the last phase, with $s=1$, leaves zero pending sources. Summing
phase costs over both geometric sequences gives $\Ot(n\sqrt{k})$,
including election and the final OR tests. In parallel, run the gossiping
protocols of Theorem~\ref{thm:arc} and Corollary~\ref{cor:surplus} with
dummy originals at non-sources. The branches have separate state and
clocks. A negative pending-source OR or a full committed gossiping
ledger is a common completion certificate. Stop at the first such event.
Every real record has then reached all stations.
\end{proof}

\section{Supporting proofs and estimates}\label{app:proof-details}

\subsection{Finite activation schedules}\label{app:activation}

\begin{proof}[Proof of Lemma~\ref{lem:activation}]
Put $J=\tau(n)$ and $b=aL_0$. Sample all table entries with
$j\ge\omega_v$ independently, with transmission probability
\[
 2^{-i}\frac{b}{j-\omega_v+2b}.
\]
The load of a slot is the sum of the transmission probabilities
of its activated labels.

Suppose a table fails and consider a failing activation
pattern of minimum size $s$. Let $j_0$ be its first activation
frame and $r_j$ the number of labels activated by frame $j$.
If $r_j<s$ and $j-j_0+1\ge\tau(r_j)$, those $r_j$ labels
alone fail on the first $\tau(r_j)$ frames of the same test,
contradicting minimality. If $r_j=s$, the tested interval
already bounds its length by $\tau(s)$. Therefore
$j-j_0+1\le\tau(r_j)$ at every tested frame. Since each
activated label has age $j-\omega_v\le j-j_0$, its
contribution to the first-slot load is at least
$b/(\tau(r_j)+2b)$. The load there is at least
$r_j/(ar_j+2)\ge1/(a+2)$.

Fix a tested pattern satisfying this length condition. The sum
of its last-slot loads is at most
\[
 s\,2^{1-d}\left(\tfrac12+b\ln(1+J/(2b))\right).
\]
This follows by summing $b/(x+2b)$ over integer ages
$0\le x<J$, bounding the positive-age terms by an integral,
and applying the last-slot factor $2^{1-d}$. We have
$2^{d-1}\ge\log(4n)$ and $J/(2b)=an/2$. For $a=128$ and
$n\ge2$, $\ln(1+an/2)\le \log(an)\le3\log(4n)$.
In particular, since $2^{d-1}\ge\log(4n)$,
\[
 s\,2^{1-d}\bigl(\tfrac12+b\ln(1+J/(2b))\bigr)
 \le s\left(\frac{1}{2\log(4n)}+3b\right)
 \le4bs=\frac{\tau(s)}{32}.
\]
At most $\tau(s)/32$ frames end with load greater than one.
In particular at least half have a slot with load at most one.
In each such frame choose the first such slot and denote its load
by $f=\sum_v p_v$, where $p_v$ is the transmission probability
of label $v$ there. If this is the first slot of the frame,
$f\ge1/(a+2)$ by the length condition. Otherwise thinning halves
a load greater than one, so $f>1/2$. Thus $1/(a+2)\le f\le1$.

For $0\le p_v\le1/2$, the chord bound for the concave function
$\ln(1-p_v)$ gives $1-p_v\ge4^{-p_v}$. By independence, the
singleton probability in the chosen slot is
\[
 \prod_v(1-p_v)\sum_v\frac{p_v}{1-p_v}
 \ \ge\ f\,4^{-f}\ \ge\ \frac{1}{4(a+2)} .
\]
The chosen slots belong to distinct frames and use independent
entries. Thus the probability that this fixed pattern fails is at most
\[
 \exp\!\left(-\frac{\tau(s)}{8(a+2)}\right)
   = \exp\!\left(-\frac{1024}{65}sL_0\right)
 \qquad(a=128).
\]

Choosing $s$ labels and assigning each one of the $J$ frames or
permanent inactivity gives at most $(N(J+1))^s$ patterns.
The interval start is determined by the earliest finite activation. Since $n\le N$ and
$L_0=\lfloor\log(2N)\rfloor\ge2$, we have
$\ln N\le L_0$ and $\ln L_0\le L_0$.
Because $J+1\le 2J=2^{15}nL_0$, we have
\[
 \ln(N(J+1))\le 2\ln N+\ln L_0+15\ln 2\le11L_0 ,
\]
where $15\ln 2\le8L_0$ because $L_0\ge2$. The length condition depends only on the activation pattern.
Every failing table has a minimum-size failure satisfying it. For each
such pattern, the selected slots are determined by the activation
frames and transmission probabilities, not the sampled entries. We
can therefore take a union bound over this deterministic family of
patterns. The probability of any failure is at most
\[
 \sum_{s=1}^{n}\exp\!\left(-\frac{309}{65}sL_0\right)
 \ \le\ \frac{1}{e^{(309/65)L_0}-1}
 \ \le\ \frac{1}{e^{618/65}-1}
    \ <\ 1 .
\]
Here $309/65=1024/65-11$ and $618/65>\ln2$. Hence with
$a=128$ the sum of the failure bounds is strictly below one.
The enumeration in Section~\ref{sec:model} finds a valid table.
Its simultaneous guarantee covers activation patterns induced by
earlier receptions in the same execution.
\end{proof}

\subsection{Trial windows and deadline estimates}\label{app:trial-estimates}

\paragraph{Costs before balancing.}
Put $L_N=\log(2N)$ and recall $\blen(n)=nL_N\lambda_0$.
The estimates below apply uniformly to valid trials with a fixed
polynomial radius bound. The constants in the round bounds depend on
the public table constructions and that fixed polynomial bound. The
table gives the cost of each operation before threshold balancing.
\begin{center}
\begin{tabular}{@{}ll@{}}
\toprule
Contribution & Round bound \\
\midrule
Setup, collection, and control &
  $O(nL_N\lambda_0(\ell+L_N))$ \\
Cap-building and preparatory probes &
  $O(\ell L_N(n+B+t\sqrt B+t(1+h)))$ \\
Ordered passes, seeding, and sweeps &
  $O(\ell L_N(R+J_H+t^2/c))$ \\
Successful cleanup &
  $O(nL_N\lambda_0(B/h+D/t+W/R))$ \\
\bottomrule
\end{tabular}
\end{center}
Election uses $O(L_N)$ common OR windows of length $O(\blen(n))$,
including publication of the referee's original. The two final frontier
collections cost $O(\ell\blen(n))$ in total by Lemma~\ref{lem:frontier}.
Class and relay-degree half-probes each cost $O(nL_N)$.
The head-to-relay, relay-to-head, and quotient probes each run
$\ell$ times. Their respective lengths
are $O(BL_N)$, $O(nL_N)$, and $O((B+t\sqrt B)L_N)$.
In the quotient probe, a dyadic cap $k$ costs exactly two rounds
per pair, hence at most $2\lceil128k^2c_0\Lup/(\lfloor k/8\rfloor+1)\rceil$
rounds. The caps sum to less than $4B$. The last selector contributes
$\lceil128(3t)^2\Lup/c_0\rceil$ rounds once per probe. Since
$c_0=\lceil t/\sqrt B\rceil$, we have $Bc_0\le B+t\sqrt B$ and
$t^2/c_0\le t\sqrt B$.
The initial weight-pruning sweep, initial and final seedings and
sweeps, and distance-table computation use a constant number of
$O((h^2+R)L_N)$ operations. There are at most $\ell$ path-doubling
scales because $1+\lceil\log_2\max\{1,h-1\}\rceil\le\ell$.
There is one additional final pass. Each uses a preparatory
probe of length $O(t(1+h)L_N)$ and an ordered pass of length
$O((R+J_H+t^2/c)L_N)$ by Lemma~\ref{lem:quotientpass}.
In particular, $J_H\ge h^2$ covers exact seeding.

Each cleanup ends with at most one negative announcement. Initial
weight pruning uses one, cap building at most $3\ell$, and doubling
at most $\ell$. There are at most $1+2\ell$
absorptions (one initial, at most $\ell$ in physical-cap building,
and at most $\ell$ during doubling), each using tree-only gathering
and a single announcement. Thus the negative iterations and
absorptions cost $O(\ell\blen(n))$. A single absorption suffices after a cleanup that publishes relays. The successful iterations are charged
once each to their certifying test. Distinct-owner accounting bounds
their number by $\lfloor B/h\rfloor+\lfloor D/t\rfloor+
\lfloor W/R\rfloor$. A successful iteration uses two witness windows,
each of length $O(\blen(n))$ by Lemma~\ref{lem:cleanup}.

\paragraph{A computable deadline.}
Stations compute the fixed cost $T_{\rm fix}(M)$ in
Theorem~\ref{thm:arc} before any receptions. Let
$U_0=(1+\lambda_0)\tau(n)$ be a full broadcast window and let
$P_a$ be the sum of the partial-selector lengths in one half-probe
of cap $a$. Put $s=1+\lceil\log_2\max\{1,h-1\}\rceil$.
Let $Q_0$ be the length of the quotient probe above, and $P_*$ the
sum of the preparatory selector length and the $4P(J)$ rounds of
Appendix~\ref{app:ordered-schedules}. Pad the election to
$\lceil\log_2 N\rceil$ queries. A tree gather and announcement use
$T_g=2U_0+n-1$ rounds. One frontier collection takes
$T_f=T_g+\ell(P_n+n-1+U_0)$, reusing the tree schedule.
With $E_h=128(3h)^2\Lup$ for exact seeding, take
\[
\begin{aligned}
 T_{\rm fix}(M)={}&(\lceil\log_2 N\rceil+1)U_0+2P_n+
                 \ell(P_B+P_n+Q_0)\\
 &+3E_h+512\cdot7R\Lup+(s+1)P_*\\
 &+2U_0(1+3\ell+s)+(1+\ell+s)T_g+2T_f .
\end{aligned}
\]
The first line covers election, publication of $r$'s original, and the
initial and repeated probes. The second includes seeding before
absorption, for distances, and at completion. The five sweeps outside
the passes have budgets $2R,2R,R,R,R$ in execution order. The last
line counts negative cleanups, absorptions, and frontier collections.
Reserve these slots even for empty operations. A successful cleanup
adds exactly $2U_0$ rounds before the next test. Thus the stated
deadline is public and has the same bound as the four rows above
with $W$ replaced by $80KM$.

To verify~\eqref{eq:arccost}, sum the four table rows, including the
class and relay-degree probes (absorbed by the setup). Let
$C_{\rm win}$ be a common constant in the four estimates. Since $d_N=\lceil L_N\rceil/\ell\ge1$,
\[
 L_N\le d_N\ell,\qquad
 nL_N\lambda_0(\ell+L_N)\le 2d_N^2n\ell^2\lambda_0.
\]
Also $\ell L_N\le d_N^2\ell^2$ and
$nL_N\lambda_0\le d_N^2 n\ell\lambda_0$.
The $\ell L_N n$ term is at most $d_N^2n\ell^2\lambda_0$.
Consequently the total is at most $3C_{\rm win}d_N^2$ times the bracket in
\eqref{eq:arccost}. This uniform bound allows one sufficiently large
deadline coefficient for all valid trials.

\paragraph{Contention balancing and rounding.}
Recall $\eta=\lambda_0/\ell^{3/2}$, so $0<\eta\le1$.
For $1\le B\le D\le n$ let
\[
 h_0=(nB^2\eta/D)^{1/3},\qquad
 t_0=(nD^2\eta/B)^{1/3}.
\]
The positive unrounded contention terms have fixed product, so their
sum is minimized when they are equal, by AM--GM. Indeed,
\[
 h_0t_0\ell^{5/2}=\frac{n\ell\lambda_0 B}{h_0}
 =\frac{n\ell\lambda_0 D}{t_0}
 =(n^2BD)^{1/3}\ell^{3/2}\lambda_0^{2/3}=:F.
\]
The root $h_0$ can be smaller than one. Since $t_0/h_0=D/B\ge1$ and
$t_0^3\le n^3\eta\le n^3$, the integer choices
$h=\lceil h_0\rceil$ and $t=\lceil t_0\rceil$ satisfy
$1\le h\le t\le n$. The upward rounding gives
\[
 \begin{aligned}
 n\ell\lambda_0(B/h+D/t)&\le2F,\\
 ht\ell^{5/2}&\le F+(1+h_0+t_0)\ell^{5/2}\\
 &\le F+3n\ell^2\lambda_0.
 \end{aligned}
\]
For the last inequality, $h_0\le t_0\le n\lambda_0^{1/3}/\sqrt\ell$,
$\sqrt\ell\le n$, and $\lambda_0\ge1$.

For $c_*=t/(h\sqrt\ell)$, $c=\lceil c_*\rceil$ satisfies
$1\le c\le t$. If $c_*>1$, then $c_*\le c\le2c_*$, so
$ch^2\ell^3\le2ht\ell^{5/2}$ and $t^2\ell^2/c\le ht\ell^{5/2}$.
If $c_*\le1$, then $c=1$, and the head-only schedule gives
$(h^2+t^2)\ell^2\le2ht\ell^{5/2}$ since $h\le t\le h\sqrt\ell$.
In both cases
$\ell^2(J_H+t^2/c)\le3ht\ell^{5/2}$. If no heavy demand exists,
the physical scan is empty. The remaining probes satisfy
\[
 \ell^2(B+t\sqrt B+t(1+h))\le n\ell^2+3ht\ell^{5/2},
\]
because $t(1+h)\le2ht$ and
$h\sqrt\ell\ge(n/D)^{1/3}B^{2/3}\lambda_0^{1/3}\ge\sqrt B$.
Inserting these bounds into the bracket of~\eqref{eq:arccost} gives
at most
\[
 20n\ell^2\lambda_0+8F+R\ell^2+n\ell\lambda_0 W/R.
\]
This establishes~\eqref{eq:balanced-trial}, including rounding at
$h_0<1$ and the boundary cases $c=1$ and $B=D$.

\paragraph{Density parameters and radius rounding.}
For $n\le M\le2n^2$, define
$K_0=n^{3/5}M^{-1/5}\lambda_0^{1/5}$. From
$1\le\lambda_0\le\ell\le n$ we get
$1\le n\lambda_0/2\le K_0^5=n^3\lambda_0/M\le n^3$.
Thus $K_0\le K=\lceil K_0\rceil\le\min\{n,2K_0\}$.
The integer cap $B=\min\{n,\lceil M/K\rceil\}$ satisfies
$1\le B\le D=n$ and $B\le 2M/K$, since $M/K\ge1$.
On a valid trial, $bK\le m-n\le M$ gives $b\le B$, and
$|L_{\rm tag}|\le D$ by~\eqref{eq:tag-cap}.
The contention rounding just proved applies to these public caps.

For each relay, the half-probe estimate $q_v$ is at most
$d_v=\indeg_{G[L]}(v)$ and $k(v)$ is the least dyadic integer at
least $2q_v+1$. Consequently
$k(v)\le4(d_v+1)$, and $k(v)\le\kappa$ since $d_v\le2K$.
The least power of two $\kappa\ge4K+1$ satisfies
$\kappa<2(4K+1)\le10K$. In particular, the exact upper bound
$w(v)=\kappa k(v)\le\kappa^2$ proves $w_{\max}\le\kappa^2$
(including the empty relay set). In addition,
$W\le40K(n+m)\le80KM$ for $M\ge m$. These inequalities make the
constant in the weight proxy explicit.

With the rounded $K$, set $R_0=\sqrt{nKM\lambda_0/\ell}\ge1$.
Then $R=\max\{\kappa^2,\lceil R_0\rceil\}$ ensures both
$R\ge w_{\max}$ and $R\ge R_0$. The ceiling adds at most one,
and we bound the effect of the maximum using
\[
 \begin{aligned}
 K^2/R_0&=K^{3/2}\sqrt{\ell/(nM\lambda_0)}\\
 &\le2^{3/2}n^{2/5}M^{-4/5}\lambda_0^{-1/5}\sqrt\ell\\
 &\le2^{3/2}n^{-2/5}\sqrt\ell=O(1).
 \end{aligned}
\]
For $n\ge2$, $\ln n/n^{2/5}\le5/(2e)$ (maximize over positive
real $n$). Hence $\ell\le2+\ln n/\ln 2\le4n^{2/5}$.
Together with $M\ge n$ this bounds $K^2/R_0$ by $2^{5/2}$.
Since $\kappa\le10K$ and $\lceil R_0\rceil\le2R_0$, we obtain the
uniform bound $R_0\le R\le600R_0$. Since $K\le n$ and
$M\le2n^2$, this also gives $R=O(n^2)$, using
$\lambda_0\le\ell$. The polynomial radius condition of
Lemma~\ref{lem:quotientpass} therefore holds. The actual radius terms obey
\[
 R\ell^2+\frac{n\ell\lambda_0 W}{R}
 \le (R/R_0+80)R_0\ell^2=O(R_0\ell^2),
\]
using $R\ge R_0$ and $W\le80KM$.

At $K_0$ the unrounded count and relay costs coincide, since
\[
 \begin{aligned}
 n(M/K_0)^{1/3}\ell^{3/2}\lambda_0^{2/3}&=\Phi(M),\\
 \sqrt{nK_0M}\,\ell^{3/2}\lambda_0^{1/2}&=\Phi(M).
 \end{aligned}
\]
With $K\ge K_0$ and $B\le2M/K$, the actual count term is at most
$2^{1/3}\Phi(M)$. Since $K\le2K_0$, $R_0\ell^2\le\sqrt2\Phi(M)$.
Finally,
$n\ell^2\lambda_0/\Phi(M)\le n^{-1/5}\ell^{1/2}\lambda_0^{2/5}
=O(1)$ because $M\ge n$ and the logarithmic factor is subpolynomial.
This verifies every substitution in~\eqref{eq:density-parameters} and
the claimed uniform cost $O(d_N^2\Phi(M))$. The restart argument in
Section~\ref{sec:doubling} then uses this single constant across the
density estimates. Appendix~\ref{app:auxiliary} proves the analogous
surplus balance directly with the refined relay weights.

\subsection{Ordered schedules with gaps}\label{app:ordered-schedules}

\begin{proof}[Proof of Lemma~\ref{lem:streams}]
Replace $k$ by $\max\{2,k\}$ if necessary, and put
$a_0=\lceil a_*\rceil$, $P_0=2NJ$, $L_*=\lceil\log_2 P_0\rceil$ and
$C_*=1024(a_0+1)$. Include each label in each row independently
with probability $1/k$. It suffices to encode each skip by an
integer from $0$ to $J$, since a longer skip leaves the horizon.
Fix $S$, the ordered demands, the starting row, and the skip lengths
after successes. For the probability calculation, continue the
independent row sequence past $J$. The prescribed skips and the
inspected history determine the next index, which is strictly larger
than every inspected index. The next row is independent of that
history. The probability of
isolating a particular member of the current demand is at
least $1/(4k)$, and these events are disjoint. Thus success
has probability at least $p=s/(4k)$, with $s=1$ for
singletons. Continue with independent trials of probability
$p$ after the last demand is served. Let $I_j\in\{0,1\}$ indicate
success at inspection $j$ (or the auxiliary trial), let $Z_j=\sum_{i=1}^jI_i$,
and let $\mathcal F_{j-1}$ denote the history before that trial. Then
\[
 \mathbb E[2^{-I_j}\mid\mathcal F_{j-1}]
 =1-\tfrac12\Pr(I_j=1\mid\mathcal F_{j-1})\le1-p/2.
\]
Iterated conditioning yields $\mathbb E[2^{-Z_q}]\le(1-p/2)^q\le e^{-pq/2}$.
For $r\le a_*k$ demands, an unfinished scan after $q$ inspections
has $Z_q<r$, hence $2^{-Z_q}>2^{-r}$. Markov's inequality therefore
gives $\Pr(\text{failure})\le2^r e^{-pq/2}$. The continuation after
completion ensures that the conditional success bound is available
at every one of the $q$ trials. With $q_s=\lceil C_* k^2 L_*/s\rceil$ (and $s=1$ for singleton lists),
\[
 2^r e^{-pq_s/2}\le P_0^{a_0 k-C_*k/(8\ln 2)}
 \le P_0^{-(2a_0+8)k}.
\]
For the count of prescriptions, encode a contender set by a padded
list of $k$ labels from $[N]\cup\{0\}$. A singleton list and its skips
use at most $a_0k$ entries each, with padding encoding the length.
The start uses one entry. Each entry has at most $P_0$ possibilities.
Thus there are at most $P_0^{(2a_0+1)k+1}$ singleton prescriptions.
For disjoint lists, assign each contender to an ordered demand index
in $\{0,\ldots,\min\{k,N\}\}$, with zero meaning unused and the
nonempty indices consecutive. The assignment uses at most $k$ entries.
The skips use at most $a_0k$ entries, and the start and size lower
bound $s$ each use one. There are at most $P_0^{(a_0+2)k+2}$ such
prescriptions. The two counts together are at most
$2P_0^{(2a_0+4)k}$, so the failure probability is at most
$2P_0^{-4k}<1/4$. The union bound thus gives one stream satisfying
all fixed prescriptions. Any scan using adaptive skips realizes
one of these prescriptions through its actual starting row and
skip lengths. Assign arbitrary values to unused skips. If such a
scan had an unfinished prefix of $q_s$ inspections within $J$, the
extended scan for that prescription would fail at inspection $q_s$.
Consequently the finite stream inherits the inspection guarantee.

For the acceptance test, enumerate the contender sets, lists, starts,
and gap prescriptions above. Reject a table if a scan reaches
$q_s$ inspections within the horizon with demands still unserved.
The test concerns scans that exhaust their inspection budgets.
The union bound ensures that the finite search finds an accepted
table determined by the public parameters.
\end{proof}

\begin{proof}[Proof of Lemma~\ref{lem:joint}]
Sample the entries independently, with label probabilities
$1/k$ in $F$, $1/c$ in $F'$, and a uniform choice of radius.
As above, enlarge a cap of one to two and use $a_0,P_0,L_*,C_*$
as just defined. For the head-only scans, the preceding count and
probability bound give probability less than $1/4$ that any scan
violates the budget $q_1=C_*k^2L_*$. If $c=1$, there are no exit
demands and this suffices.
For a fixed list, start, and skips, the same moment argument bounds
failure after $q$ inspections by $2^r\exp(-pq/2)$ when every conditional
success probability is at least $p$.

For exit demands, group support sizes in $[s,2s)$ for dyadic
$s$. Head isolation, radius choice, and relay isolation are independent,
with respective probabilities at least $1/(4k)$, $1/d$, and
$|S|/(4c)\ge s/(4c)$. Their product is at least $s/(16kcd)$.
For a fixed dyadic $s$ and list length $1\le r\le a_0k$, encode
$U$ and the start in at most $k+1$ entries with at most $P_0$
possibilities each. A padded support list, head, radius, and skip
use at most $2s+3\le5s$ entries per demand. Thus at most
$P_0^{2k+5rs}$ prescriptions occur for these $s,r$. Set
\[
 q_{s,r}=\left\lceil C_*kcd(k/s+r)L_*\right\rceil.
\]
The failure probability of a fixed prescription is at most
$P_0^{r-C_*(k+rs)/(32\ln 2)}\le P_0^{-16(k+rs)}$.
After multiplying by the description count and summing over all
positive list lengths and dyadic classes $s\le N$, the bound is at most
\[
 N P_0^{-14k}\sum_{r=1}^{\infty} P_0^{-11r}
 =\frac{N P_0^{-14k}}{P_0^{11}-1}<1/4.
\]
Consequently the head-only and exit-class tests have total failure
probability less than one. To analyze a mixed scan, restrict it to
head demands or to exit demands in one size range. Each retained
demand inspects the same consecutive frames. The skipped inspections
of other demands, together with the original skips, become permitted
gaps. The class inspection bound therefore applies to this restricted
scan, including its unfinished prefixes.
If class $[s,2s)$ contains $r_s$ demands, the nonempty classes
satisfy $\sum_s1/s<2$ and $\sum_s r_s\le a_0k$. There are at
most $a_0k$ ceiling errors. Including the head-only subsequence,
the total is at most
\[
 q_1+\sum_{s:r_s>0}q_{s,r_s}
 \le C_*k^2L_*+C_*kcd(2k+a_0k)L_*+a_0k
 \le C_*(a_0+4)k^2cdL_* .
\]
Only the class of a prefix's final demand can be unfinished. An
unfinished class has strictly fewer inspections than its budget,
so summing the budgets also controls unfinished mixed prefixes.
Test head-only prescriptions and each
nonempty exit-size class separately, rejecting exactly the unfinished
prefixes that reach their inspection budgets inside the horizon. The
projection argument proves that this finite test suffices for mixed
lists. The simultaneous probability bound ensures that lexicographic
enumeration finds an accepted table.
\end{proof}

\paragraph{Choosing the horizon.}
Use $a_*=a_0=2$, so $C_*=3072$, and write
$L_*(J)=\lceil\log_2(2NJ)\rceil$. For a gap-free permutation
selector with cap $k\ge2$, take the least dyadic $J$ satisfying
$J\ge C_*k^2L_*(J)$ and use its first $C_*k^2L_*(J)$ rows.
A cap of one may be enlarged to two.

In Lemma~\ref{lem:quotientpass}, let
$d=1+\lfloor\log_2(2R)\rfloor$. Define
\[
 \begin{aligned}
 q_{\rm frame}(J)&=C_*(8h)^2L_*(J)
   \begin{cases}1,& c=1,\\6cd,&c>1,\end{cases}\\
 q_{\rm exit}(J)&=\left\lceil C_*(7t)^2L_*(J)/c\right\rceil,\\
 P(J)&=1+q_{\rm frame}(J)+q_{\rm exit}(J)+3072R\Lup .
 \end{aligned}
\]
Choose the least dyadic $J\ge\max\{d,P(J)\}$ and run $P(J)$ cycles
of four rounds each. Both tables have $J$ entries. If a route were
unfinished at the end, it would have used at most $3072R\Lup$
waiting cycles and at most $q_{\rm frame}(J)+q_{\rm exit}(J)$
other cycles by the prefix bounds. This contradicts the extra
cycle in $P(J)$. The argument applies separately to every route
in the same execution.

Both searches for $J$ terminate at $J\le(2nN)^{O(1)}$. Indeed, the
right sides are bounded by a fixed polynomial in $n,N$ times
$1+\log(2NJ)$, since the caps are $O(n)$ and $R$ is polynomial.
A sufficiently large fixed power of $2nN$, rounded up to a power
of two, dominates that expression. Thus $L_*(J)=O(\Lids)$ and all
table lengths and stopping times are computable before the pass.

\end{document}